*Article*

# The R-Matrix Method: Future Applications for Laboratory and Astrophysical Plasma Sources

**Anil K. Pradhan [1,*], Sultana N. Nahar [1], Man Mohan [2], Alok Kumar Singh Jha [3], Zher Samak [4], Rahla Naghma [5], Narendra Singh [6], Arun Goyal [6], Falta Yadav [2], Narendra Kumar [3], Mayank Dimri [7], Dishu Dawra [8], Divya Chari [9], Alain Ward [9], Raiden Sipes [1], Vidit Bhandari [10] and Mingyi Xu [1]**

[1] Department of Astronomy, The Ohio State University, Columbus, OH 43210, USA; nahar.1@osu.edu (S.N.N.); xu.4959@buckeyemail.osu.edu (M.X.)
[2] Department of Physics and Astrophysics, University of Delhi, New Delhi 110007, India; drmanmohan.05@gmail.com (M.M.); yadav.falta3103@gmail.com (F.Y.)
[3] School of Physical Sciences, Jawaharlal Nehru University, New Delhi 110067, India; aloksinghjha@gmail.com (A.K.S.J.); narend49_sps@jnu.ac.in (N.K.)
[4] Department of Physics, Al Aqsa University, P.O. Box 4051, Gaza, Palestine; zhersamak30@gmail.com
[5] School of Physics, Devi Ahilya Vishwavidyalaya, Indore 452001, India; rahlanaghma@gmail.com
[6] Department of Physics, Zakir Husain Delhi College, University of Delhi, New Delhi 110002, India; nsingh76@yahoo.co.in (N.S.)
[7] Department of Physics, Shivaji College, University of Delhi, New Delhi 110027, India
[8] Department of Physics, Ramjas College, University of Delhi, New Delhi 110007, India
[9] Department of Physics, The Ohio State University, Columbus, OH 43210, USA; chari.16@osu.edu (D.C.)
[10] Department of Physics, Denison University, Granville, OH 43023, USA; bhanda_v1@denison.edu
[*] Correspondence: pradhan.1@osu.edu

## Abstract

The R-matrix method has long been employed as a powerful and versatile approach to treat a variety of atomic processes. Its main application has been in spectral analysis and modeling of astrophysical and laboratory sources. We describe up-to-date developments and R-matrix calculations for radiative and collisional processes in complex atomic systems and plasma effects for numerical simulations under wide-ranging physical conditions in astronomical objects such as stellar atmospheres in non-local thermodynamic equilibrium (NLTE); the interstellar medium; black hole environments and active galactic nuclei; and in high-energy-density (HED) environments such as high-intensity lasers, plasma fusion devices and stellar interiors. In particular, results are presented for atomic cross-sections for photoionization, electron impact excitation and electron–ion recombination, as well as for plasma effects in HED sources. Focusing on autoionizing resonances that characterize R-matrix cross-sections, we find that their energy distribution is attenuated by varying temperature and density due to Doppler, collisional and Stark effects. As such, atomic cross-sections become not only functions of energy, but also dependent on temperature and density of the plasma source. Large-scale projects such as updates to the Opacity Project and the Iron Project, and potential use of machine learning and AI algorithms are also discussed.

## 1. Introduction

Atomic processes in plasmas span a wide range of physical effects. Any theoretical treatment of their variety requires a methodology that is rigorous and accurate, encompass-ing state-of-the-art physics and computationally powerful techniques on the most advanced high-performance computing platforms. At the same time, owing to various applications in laboratory and astrophysical environments, the method needs to be generally applicable to physical conditions therein. Also, since spectroscopic analysis is the primary diagnostic scientific tool, the method must be rooted in and related to experimental and observational spectroscopy. The R-matrix method meets these requirements and can address outstanding and fundamental problems in atomic physics, plasma physics, astronomy, and other scientific areas. It was developed as the R-matrix theory of nuclear reactions [1] and was adapted for atomic and molecular processes [2], using the close-coupling (CC) approximation to represent the total (e + ion) wavefunction expansion (Equation (1)). The R-matrix method and computational methodology were later extended to large-scale projects such as the Opacity Project (OP) [3–5], and follow-up projects such as the Iron Project (IP) [6,7], and recently to the R-matrix calculations for opacities (RMOP) project [8–13]. Groups of practitioners of the R-matrix methodology involve many institutions worldwide, including those in the US, Europe, and India. R-matrix researchers have extended the techniques to incorporate myriad plasma effects and novel applications [14–20], and potentially to other fields such as nanoscience, biomedicine, and high-energy laboratory devices [21–25]. In addition, variants of the R-matrix methodology have been developed, such as the B-spline R-matrix (BSR) method [26] and pseudo-state expansion for electron collisions [27]. The R-matrix method has also been employed for molecular calculations [28,29].

R-matrix calculations are mainly aimed at spectral analysis of plasma sources. The wide variety of their applications is exemplified by results for various atomic processes given in this paper. The R-matrix method is particularly suited for the low-energy region where electron correlation effects are important and included via a close-coupling wavefunction expansion in Equation (1). However, the larger the CC expansion, with more core or target ion energy levels included in the (e + ion) wavefunction expansion (Equation (1)), the higher the energy range that is accurately considered, for example, in the ongoing calculations for Fe ions under the new RMOP project described below. Future R-matrix work is also designed for HED plasmas, including those in astrophysical objects, high-intensity laser-produced plasmas, and those in inertial and magnetic confinement fusion sources, etc. Of particular contemporary interest are ultra-fast, high-intensity laser-produced plasmas, warm-dense matter, etc. ([21], and references therein).

The rest of the article is organized in sections and subsections according to the following outline. Section 2 is a brief description of theoretical approximations employed in R-matrix calculations as well as more approximate methods, with references to prior work. Sections 3 and 4 sketch large-scale projects, the Opacity Project and the Iron Project respectively, that have been the most extensive source of radiative and collisional R-matrix data, as well as new extensions such as the RMOP project. Section 5 outlines the application of collisional and radiative datasets for applications through collisional-radiative models of spectral line emissivities and ratios for direct comparison with observations to determine plasma conditions and abundances of constituent elements. Section 6 refers to theoretical data and experimental benchmarking that have been extensively covered in previous volumes. Section 7 is a collection of recent R-matrix calculations, or extensions thereof, comprising results for electron impact excitation, photoionization, (e + ion) recombination, line emissivity ratios and opacities. In addition, results are also presented for plasma effects on atomic cross-sections as a function of temperature and density that are of particular relevance to HED plasma sources, and potentially novel applications in nanobiotechnology. Finally, we explore the possibility of using an AI-based algorithm for prediction of observable quantities, with an example of complementing line ratio analysis using R-matrix data to study the evolution of galaxies.

## 2. Theory and Computations

The R-matrix method implements the close-coupling (CC) approximation, and myriad computational pathways and codes have been described in many previous works, such as adaptations for the Opacity Project, the Iron Project, and other applications discussed below (e.g., [2–5,30]). The basic expression is a superposition of the $(N+1)$-electron wavefunctions of an $(e + \text{ion})$ system, with the ion in various states of excitation. For a given (e + ion) symmetry — total angular, spin and parity symmetry — the wavefunction expansion may be expressed as

$$\Psi_E(e + \text{ion}) = A \sum_i \chi_i(\text{ion})\theta_i + \sum_j c_j \Phi_j, \tag{1}$$

where $\chi_i$ are eigenfunctions of the $N$-electron target or core ion in states $S_iL_i(J_i)\pi_i$, $\theta_i$ describes the incident electron in channels $i$, and the $\Phi_j$ are bound channel (e + ion) functions that account for short-range correlation and orthogonality. Diagonalization of the (e + ion) Hamiltonian yields asymptotic wavefunctions for both bound states ($E < 0$) and continuum states ($E > 0$), from which collisional and radiative parameters — collision strengths, oscillator strengths and photoionization cross-sections — may be obtained in a self-consistent manner. In particular, the quantum interference between open channels with $E > 0$ and closed-channel $E < 0$ wavefunctions gives rise to Rydberg series of autoionizing resonances that dominate the continuum up to all excited levels of the core ion included in an ab initio manner.

Relativistic effects are considered either in the semi-relativistic Breit–Pauli R-matrix (BPRM) method [7], or fully relativistic Dirac R-matrix (DARC) method [31].

### *2.1. Breit–Pauli R-Matrix Method*

In the BPRM method [5,6] relativistic effects are included in the Breit–Pauli approximation where the Hamiltonian of the (N+1)-electron system is

$$H_{N+1}^{\text{BP}} = \sum_{i=1}^{N+1} \left\{ -\nabla_i^2 - \frac{2Z}{r_i} + \sum_{j>i}^{N+1} \frac{2}{r_{ij}} \right\} + H_{N+1}^{\text{mass}} + H_{N+1}^{\text{Dar}} + H_{N+1}^{\text{so}} \tag{2}$$

The curly-bracketed term is the non-relativistic Hamiltonian, and the additional terms are the relativistic one-body correction terms, the mass correction, $H^{\text{mass}} = -\frac{\alpha^2}{4}\sum_i p_i^4$, Darwin, $H^{\text{Dar}} = \frac{Z\alpha^2}{4}\sum_i \nabla^2(\frac{1}{r_i})$, and the spin–orbit interaction, $H^{\text{so}} = Z\alpha^2 \sum_i \frac{1}{r_i^3} \mathbf{l_i}.\mathbf{s_i}$, where $p_i$ is the momentum of an electron, $\alpha$ is the fine structure constant, and $\mathbf{l_i}, \mathbf{s_i}$ are the orbital and spin angular momenta.

Figure 1 shows the schematics of the BPRM codes employed in the OP, IP, and RMOP projects described below. The various branches in (Figure 1) entail relativistic effects in intermediate LSJ coupling in the Breit–Pauli formulation including one-body terms in the (e + ion) Hamiltonian. An accurate configuration interaction representation of the core ion states is obtained by two atomic structure codes, **SUPERSTRUCTURE** [32] and **CIV3** [7]. The first two R-matrix codes, **STG1,STG2**, are then employed to generate the multipole integrals and algebraic coefficients and set up the (N + 1)-electron Hamiltonian corresponding to the coupled integro-differential equations. The Hamiltonian is diagonalized in **STGH**; in BPRM calculations the diagonalization is preceded by LSJ recoupling in **RECUPD**. The R-matrix basis set of functions and the dipole matrix elements so produced are then input into **STGB** for bound state wavefunctions, **STGF** for continuum wavefunctions, **STGBB** for radiative transition probabilities, and **STGBF** for photoionization cross sections. In addition, **STGF(J)** is used to obtain collision strengths for electron impact excitation in LS or intermediate coupling and fine structure transitions.

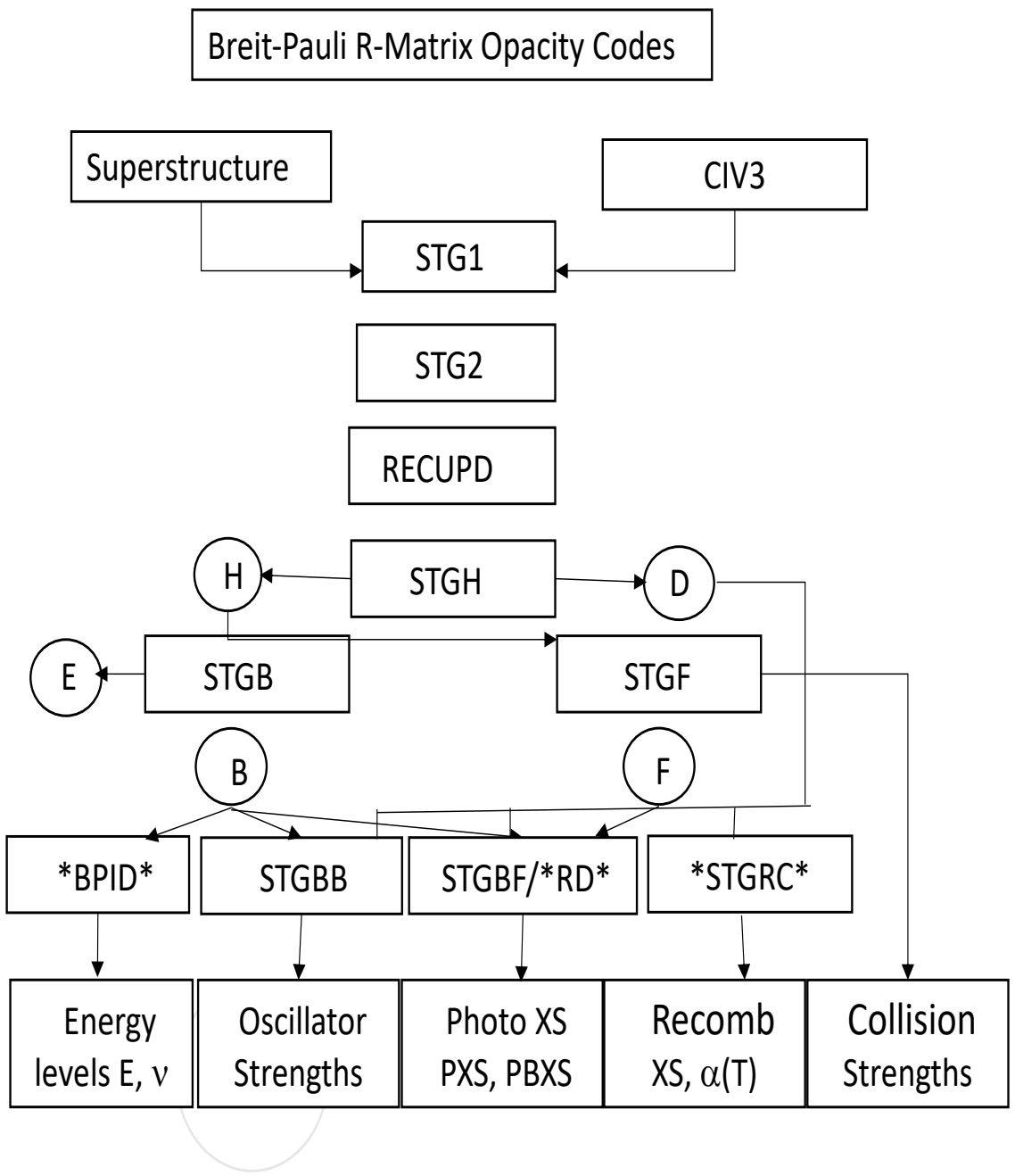

**Figure 1.** The Breit–Pauli R-matrix codes for opacities (RMOP) calculations [8]. Various stages of BPRM calculations through codes referred to with the prefix “STG” are shown and discussed in detail in earlier works (e.g., [4,5]). Intermediate datasets are shown with circles: Hamiltonian matrix elements (H), eigenenergies of the (e + ion) system (E), bound state wavefunctions (B), free (continuum) wavefunctions (F), and dipole matrix elements (D). The physical parameters from the interconnected codes for practical applications are given in boxes in the last row.

### *2.2. Dirac R-Matrix Method*

In the Dirac atomic *R*-matrix method, the Dirac Hamiltonian (in au) for the $(N + 1)$-electron system is given as

$$H^{N+1} = \sum_{i=1}^{N+1} \left[ -ic\,\boldsymbol{\alpha} \cdot \boldsymbol{\nabla} + (\beta - 1)c^2 - \frac{Z}{r_i} + \sum_{j=i+1}^{N+1} \frac{1}{|r_j - r_i|} \right], \tag{3}$$

where indices $i$ and $j$ denote the individual electrons, $\boldsymbol{\alpha}$ and $\beta$ are the usual Dirac matrices, and $Z$ represents the charge of an infinitely heavy point nucleus. On the right-hand side of the Hamiltonian, the first three one-electron terms are the usual momentum, mass and the electron–nucleus Coulomb attraction. The Coulomb electron–electron repulsion is represented by the final two-electron term. The bound orbitals in relativistic *R*-matrix calculations are obtained from the multiconfiguration Dirac–Fock (MCDF) method GRASP [33]. The relativistic single-electron wavefunction has the following form

$$\phi_{n\kappa m} = \frac{1}{r} \begin{pmatrix} P_{n\kappa}(r)\, \chi_{\kappa m}(\theta, \phi, \sigma) \\ -i\, Q_{n\kappa}(r)\, \chi_{-\kappa m}(\theta, \phi, \sigma) \end{pmatrix}, \tag{4}$$

where $n$ is the principal quantum number, $k$ stands for the Dirac angular quantum number, $P_{nk}(r)$ and $Q_{nk}(r)$ are large and small radial components of the one-electron wavefunctions, and $\chi_{\kappa m}(\theta, \phi)$ is the spinor spherical harmonic function.

The computer codes used in DARC calculations are shown in Figure 2. As required by the CC R-matrix formulation, the (e + ion) wavefunction expansion begins with the core or target ion wavefunctions. In DARC calculations, these are computed with the relativistic code GRASP [33] in jj-coupling, whereas in the BPRM codes the ion wavefunctions are computed in intermediate LSJ coupling using SUPERSTRUCTURE [32] or CIV3 [7] codes.

The DARC computational sequence begins with GRASP0, which generates the relativistic target-ion wavefunctions and bound orbitals. The output is then processed by DSTG0, which provides the interface between the atomic-structure and scattering calculations by preparing the target data for subsequent R-matrix stages. DSTG1/ORBS constructs the continuum orbitals, while DSTG1/INTS evaluates the corresponding radial integrals. The coupled scattering channels are assembled in DSTG2, where the angular coupling coefficients, continuum Hamiltonians, asymptotic scattering coefficients, and dipole matrix elements required for photoionization calculations are generated. The Hamiltonian matrices are subsequently diagonalized by DSTGH to obtain the R-matrix quantities. Finally, PDSTG3 performs the outer-region calculations by matching the inner-region solutions to their asymptotic forms and evaluating the resulting photoionization cross sections.

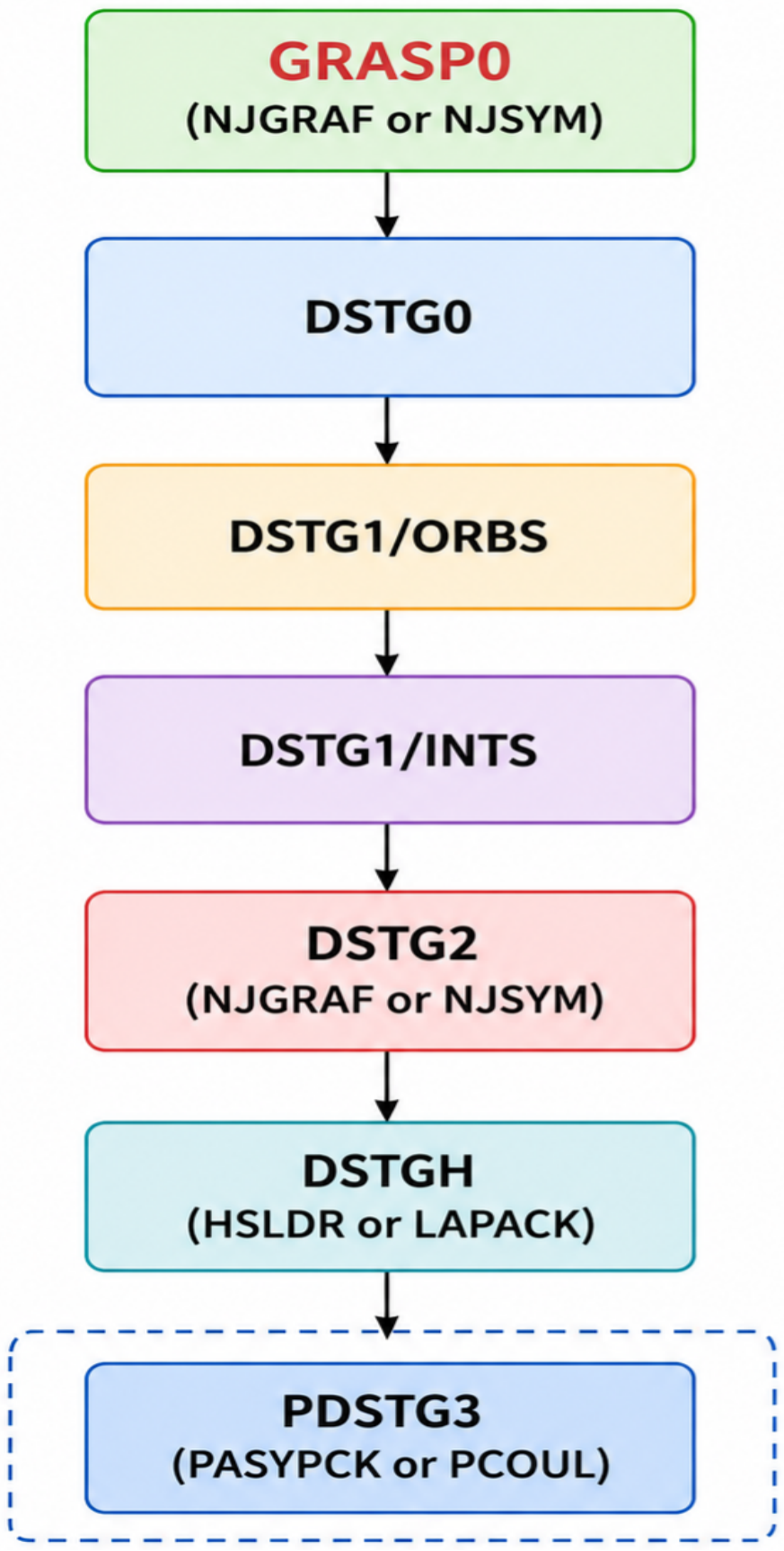

**Figure 2.** The DARC code used for relativistic photoionization cross-section calculations.

### *2.3. Distorted Wave (DW) Approximation*

The R-matrix method is based on the CC approximation, and as such includes channel coupling via the first term of Equation (1) on the RHS that sums over all contributing channels. Interference occurs between open and closed channels, depending on $E > E_i$ or $E < E_i$ relative to the threshold energy $E_i$ where resonances converge. The DW approximation, or its relativistic version RDW, neglects channel coupling and therefore does not include resonances ab initio as in the R-matrix method. However, it is simpler and possible to also take account of resonance structures approximately *without* coupling among all channels, but only between the initial and final states. For example, the University College London DW code has been used to include resonances via the second sum on the RHS of Equation (1), which are otherwise considered “bound channels” [34]. The Flexible Atomic Code (FAC) [35] DW or “FAC R-matrix” (RDW) may both contain resonances without complete channel coupling in the Hamiltonian, i.e., without the summation in the first term on the RHS of Equation (1). The differences between the traditional R-matrix method and DW approximations may manifest themselves for weak transitions that are most susceptible to coupling and resonance effects, or for complex atomic systems such as Fe II with a dense energy level structure and overlapping resonance profiles in myriad Rydberg series converging on to those target energies. Detailed comparisons are therefore necessary to ascertain the precise impact not only on collision strengths, but also on Maxwellian-averaged rate coefficients and line emissivities.

### *2.4. LS-to-Intermediate Coupling Transformation*

Owing to the difficulty of BPRM or DARC calculations, a simplified approach may be adopted. The basic R-matrix calculations are carried out in LS coupling, followed by an algebraic transformation to intermediate coupling using *term coupling coefficients* for the target ion obtained from **SUPERSTRUCTURE** [32] in the Breit–Pauli approximation. This simpler approximation has been utilized in codes such as JAJOM and STGFJ [6], and intermediate coupling frame transformation (ICFT) calculations [36,37] for collision strengths for many ions and excited levels. Resonance structures are preserved as in the LS coupling R-matrix calculations, and the results are in good agreement with full BPRM calculations for multiply charged ions and strong transitions. However, for weakly coupled transitions there may be larger uncertainties, and a careful comparison with BPRM or DARC results should be made when available. While BPRM includes fine structure in intermediate coupling, i.e., **L + S = J**, DARC or RDW is in jj-coupling. Nevertheless, the naturally occurring energy levels must be the same regardless of the algebraic coupling scheme employed.

### *2.5. Independent Resonance Approximation (IRA)*

It is also simpler than the R-matrix method to consider resonances independently by obtaining autoionization and radiative decay rates and energies of bound levels obtained in an atomic structure calculation. Such a simplification is particularly useful in computing dielectronic rate coefficients ([5], and references therein). In addition, resonance profiles may be obtained by numerical fitting to known functional forms with computed autoionization widths in an otherwise DW-type calculation.

## 3. The Opacity Project

The opacity due to matter interaction with radiation is the fundamental quantity for radiation transport in astrophysical and laboratory plasmas [3,5,13,38–40]. In previous OP works, R-matrix calculations were carried out with a small wavefunction expansion including the ground configuration and a limited set of excited ones in LS coupling, as described in these references. More extensive R-matrix calculations for opacities (RMOP) are in progress, especially under HED conditions such as stellar interiors and in radiative opacity experiments conducted at ICF devices at the Sandia Z facility and the Lawrence Livermore National Laboratory National Ignition Facility [8–11,41,42]. In particular, recent works incorporate plasma effects on R-matrix photoionization cross-sections where autoionizing resonances are broadened and shifted, and dissolve into the continuum with increasing density for a given isotherm [10].

With the CC wavefunction expansion in the R-matrix formulation as in Equation (1), the transition matrix element for a radiative transition to an excited bound state or for photoionization to a continuum state is given by (e.g., [5])

$$< \Psi_j || \mathbf{D} || \Psi_k >, \tag{5}$$

where the photon–ion interaction is represented by the dipole operator, $\mathbf{D} = \sum_i \mathbf{r}_i$, and the sum is over the number of active electrons.

The generalized line strength **S** is expressed as

$$\mathbf{S} = | < \Psi_j||\mathbf{D}_L||\Psi_k > |^2 = \left| \left\langle \psi_f | \sum_{j=1}^{N+1} r_j | \psi_i \right\rangle \right|^2, \tag{6}$$

where $\Psi_j$ and $\Psi_k$ are initial and final state wavefunctions. Line strengths do not explicitly involve energy differences, unlike oscillator strengths ($f_{ij}$) and radiative decay rates or Einstein A-coefficients, which for E1 dipole transitions are given by

$$f_{ij} = \frac{E_{ji}}{3g_i} S(ij), \;\; A_{ji}(a.u.) = \frac{1}{2} \alpha^3 \frac{g_i}{g_j} E_{ji}^2 f_{ij}. \tag{7}$$

$E_{ji}$ is the energy difference between initial and final states, and $g_i$, $g_j$ are statistical weight factors of initial and final states, respectively.

The photoionization cross-section ($\sigma_{PI}$) is obtained as,

$$\sigma_{PI} = \frac{4\pi^2}{3c} \frac{1}{g_i} \omega \mathbf{S}, \tag{8}$$

where $g_i$ is the statistical weight factor of the initial bound state and $\omega$ is the incident photon energy. The complex resonant structures result from channel couplings between open continuum channels ($k_i^2 \geq 0$) and closed channels ($k_i^2 < 0$) at electron energies $k_i^2$ corresponding to autoionizing states along Rydberg series $S_iL_i\,J_i\pi_i\nu_i\ell_i$, where $\nu_i$ is the effective quantum number relative to the target threshold $S_iL_i\,J_i\pi_i$.

### *R-Matrix Calculations for Opacities (RMOP)*

The new RMOP project aims to fulfill the original OP objective using the BPRM method to compute radiative data described here [13]. As mentioned above, owing to computational constraints and other effects that needed to be incorporated, the OP R-matrix calculations proved to be intractable, and most of the work had to be carried out using essentially the distorted-wave (DW) method, neglecting channel couplings. Therefore, related physical effects such as resonance profiles and plasma broadening could not be included. In recent years, we have renewed the original quest for full R-matrix calculation of opacities (RMOP), described in the RMOP series of papers in [8–11]. A comparison of the R-matrix and DW calculations for opacities has been discussed in previous works [42–44], and in particular in [8].

The RMOP calculations employ an extended version of BPRM codes including fine structure and a large close-coupling wavefunction expansion, as well as a new formulation of plasma broadening of autoionizing resonances, as shown in Figure 1. The underlying BPRM calculations are very extensive for complex atomic systems that are necessary for opacities calculations, such as the middle ionization states of iron ions, Fe XV-XXI [9], important in the solar interior at the crucial boundary between radiative and convection zones, and for ongoing experiments on inertial confinement fusion (ICF) devices such as the Sandia Z machine [41] and the Livermore National Ignition Facility [45]. This task is huge since R-matrix calculations need to be carried out for all ionization states of important elements. Those include Fe and O to begin with [9,12], but would eventually extend to others such as Ne, Mg, Si, S, Ca and Ni. However, since BPRM calculations are very laborious and intensive, the RMOP project would require considerable investment of time and effort.

The resulting calculations would yield a considerable amount of highly accurate atomic data that would be useful not only for opacities but also for many astrophysical and laboratory sources. A particular pathway that we followed in OP calculations is to proceed with calculations along an isoelectronic sequence using the same atomic structure for all ions. That simplifies the calculations considerably since the target or core ion structure is to be determined only once. The angular algebra and Hamiltonian are similar, and subsequent BPRM calculations follow the same stages up to the calculation of energy levels, oscillator strengths, and photoionization cross-sections. Also, ancillary datasets such as collision strengths and e–ion recombination cross-sections may be obtained as part of the same calculation.

## 4. The Iron Project

The goal of OP was the large-scale computation of *radiative* data, primarily energy levels, oscillator strengths, photoionization cross-sections, equation-of-state, and line broadening parameters. The follow-up Iron Project (IP) aimed at R-matrix *collisional* data [6]. In particular, relativistic effects were included in the intermediate coupling scheme using the BPRM codes [7].

The dimensionless collision strength is symmetric with respect to initial and final levels, and generally exhibits extensive resonance structures, particularly in the vicinity of excitation thresholds, arising from autoionizing levels associated with higher levels included in the CC expansion Equation (1). For most plasma applications, electrons are assumed to follow a Maxwellian distribution at a given electron temperature $T_e$, and therefore we compute the Maxwellian-averaged effective collision strengths [5],

$$\Upsilon_{ij}(T_e) = \int_0^\infty \Omega_{ij}(E) \exp\left(-\frac{E}{kT_e}\right) d\left(\frac{E}{kT_e}\right), \tag{9}$$

where $\Omega_{ij}(E)$ is the collision strength at incident electron energy $E$, and $k$ is the Boltzmann constant. The effective collision strength, $\Upsilon_{ij}(T_e)$, varies more smoothly and gradually with temperature, unlike collision strengths that are energy-dependent, and the averaging process smooths out associated resonance structures. The collisional excitation rate is related to the effective collision strength through the excitation rate coefficient

$$q_{ij}(T_e) = e^{-E_{ij}/kT_e} \, \frac{8.629 \times 10^{-6}}{g_i \, T_e^{1/2}} \, \Upsilon_{ij}(T_e) \qquad (\mathrm{cm^3\,s^{-1}}), \tag{10}$$

where $g_i = 2J_i + 1$ is the statistical weight of the initial level $i$. The collisional rate is then determined as

$$C_{ij}(cm^{-3}s^{-1}) = q_{ij}(T_e)N_iN_e, \tag{11}$$

where $N_i, N_e$ ($cm^{-3}$) are ion and electron densities respectively.

## 5. Collisional-Radiative Model

Much of the OP and IP data is used in astrophysical and laboratory plasma diagnostics with absorption lines using oscillator strengths, or emission line ratios using collisional and radiative data. Spectral line emissivities are functions of electron temperature $T_e$ and electron density $N_e$, and a collisional-radiative (CR) model can be constructed using, for example, the SPECTRA code [5,46]. The CR model is based on solving the statistical equilibrium equations for coupled level populations. In a recent work, we have computed line emissivity ratios for doubly ionized manganese Mn III transitions, and the relevant expressions are as follows [47]. The theoretical line emissivity is the amount of energy per unit time per unit volume for a given transition $j \rightarrow i$, expressed as

$$\begin{aligned} I([\mathrm{Mn\,III}]; \lambda_{ji}) = &\frac{h\nu_{ji}A_{ji}}{4\pi} \frac{N_j}{\sum_k N_k} \frac{n(\mathrm{Mn\,III})}{n(\mathrm{Mn})} \\ &\times \frac{n(\mathrm{Mn})}{n(\mathrm{H})} n(\mathrm{H}) \quad \mathrm{erg\,cm^{-3}\,s^{-1}}. \end{aligned} \tag{12}$$

$N_j$ refers to the population of the upper state. Summation over $N_k$ refers to the total population of all levels included in the CR calculation. The ratio $n(\mathrm{Mn\,III})/n(\mathrm{Mn})$ is the ionization fraction of Mn III relative to total manganese, and $n(\mathrm{Mn})/n(\mathrm{H})$ is the manganese abundance relative to hydrogen deduced from H$\alpha, \beta$, etc. In order to obtain line emissivities from Equation (12), one needs ionization fractions Mn III/Mn in the plasma source at the appropriate temperature and density, and these fractions are model-dependent [5,48,49].

Similar expressions may be used to construct CR models, as well as to include additional processes such as (e + ion) recombination in an extended collisional-radiative-recombination (CRR) model [46,50]. It should be noted that (e + ion) recombination manifests itself in emission, and some of the most prominent astrophysical lines, such as the Lyman$\alpha$ transition at 1216 Å in the UV, and Balmer H$\alpha, \beta$ at 6563 Å and 4861 Å respectively in the optical, are formed via electron–proton recombination [5].

A sample of results for Mn III collision strengths and line emissivity ratios using the CR model is given below in Section 7.3.1.

## 6. Atomic Data and Benchmarking

Modeling a wide variety of sources and physical processes requires a large and accurate database that can be readily interfaced with codes for numerical simulation. In addition to completeness and precision, the data need to have an accuracy benchmarked against experimentally measured cross-sections, transition probabilities, and other theoretically computed parameters. The OP and IP databases are widely employed in modeling codes. Although much of the data employs the R-matrix method, it is limited in accuracy and extent, as noted above, and needs to be extended with more comprehensive calculations. The OP and IP data have been updated in this manner and incorporated into another database, NORAD (Nahar-OSU-Radiative-Atomic-Data) [51], consisting mostly of R-matrix data for nearly 250 atoms and ions. Experimental benchmarking is of primary importance to ensure reliability. In addition, there are several atomic physics approximations and codes employed to generate large quantities of data that need to be compared and evaluated. A compendium of results on theoretical calculations and experimental benchmarking for photoionization is given in [52] and references therein. Collisional data sources and their evaluation for electron–ion collisions are given in [53], with an accuracy rating based on numerical methods employed.

## 7. Results and Discussion: Atomic Processes and Effects

We present new results, as well as extensions of published work, for a variety of atomic processes to illustrate the scope, extent and physical effects incorporated in R-matrix calculations. We briefly describe the wavefunction expansions, optimization, and comparison between various approximations.

### *7.1. Photoionization*

Results from ongoing calculations using the BPRM codes are presented, and compared with RDW results for background cross-sections where available.

#### 7.1.1. Photoionization Cross-Section of Cr XIII and Ca IX

The photoionization (PI) cross-sections of the ground state $1s^2 2s^2 2p^6 3s^2\,{}^1S_0$ of Cr XIII were calculated using both the Breit–Pauli *R*-matrix (BPRM) method and the relativistic distorted-wave (RDW) approximation. In the BPRM calculations, an *R*-matrix radius of 6.50 a.u. was adopted to ensure that the target orbitals were almost entirely enclosed within the inner-region sphere, matched with asymptotic wavefunctions in the outer region that contribute to the transition matrix element. A fine energy mesh with a step size of $10^{-5}$ Ry was employed to accurately resolve the resonance structures in the photoionization cross sections.

Figure 3a compares the PI cross-sections of the ground state obtained using the BPRM and RDW methods over the photon energy range of 25–50 Ry. The results from the two approaches exhibit excellent agreement across the entire energy range considered, demonstrating the consistency and reliability of the present calculations. The ionization potentials of the ground state of Cr XIII were determined to be 26.0243 Ry and 25.9981 Ry using the BPRM and RDW methods, respectively. These values agree well with the recommended NIST value of 26.0670 Ry, corresponding to percentage deviations of only 0.16% and 0.26%, respectively. The close agreement between the present theoretical results and the available NIST data validates the accuracy of the computational methods employed and confirms their suitability to investigate the photoionization properties of Cr XIII.

The calculated photoionization spectrum exhibits numerous resonance structures arising from excitations associated with both even- and odd-parity target states. The resonances associated with the even-parity target states are observed in the photon-energy range of 28.36–46.42 Ry and converge to the thresholds corresponding to the configurations and Rydberg series listed in Table 1. Similarly, the odd-parity target states generate resonance features in the photon-energy interval of 26.02–46.40 Ry, with the corresponding configurations and Rydberg series summarized in Table 2.

**Table 1.** Even-parity target states and the corresponding Rydberg series associated with the resonance structures in the photoionization spectrum.

| Target State | Rydberg Series |
| --- | --- |
| $2p^6 3d\,^2D_{3/2}$ | $np[1/2]_1,\ nf[3/2]_1$ |
| $2p^6 3d\,^2D_{5/2}$ | $np[3/2]_1,\ nf[1/2]_1$ |
| $2p^6 4s\,^2S_{1/2}$ | $np[1/2]_1,\ np[3/2]_1$ |
| $2p^6 4d\,^2D_{3/2}$ | $np[1/2]_1,\ nf[3/2]_1$ |
| $2p^6 4d\,^2D_{5/2}$ | $np[3/2]_1,\ nf[1/2]_1$ |
| $2p^6 5s\,^2S_{1/2}$ | $np[1/2]_1,\ np[3/2]_1$ |
| $2p^6 5d\,^2D_{3/2}$ | $np[1/2]_1,\ nf[3/2]_1$ |
| $2p^6 5d\,^2D_{5/2}$ | $np[3/2]_1,\ nf[1/2]_1$ |
| $2p^6 5g\,^2G_{7/2}$ | $nf[1/2]_1,\ nh[3/2]_1$ |
| $2p^6 5g\,^2G_{9/2}$ | $nf[3/2]_1,\ nh[1/2]_1$ |

**Table 2.** Odd-parity target states and the corresponding Rydberg series associated with the resonance structures in the photoionization spectrum.

| Target State | Rydberg Series |
| --- | --- |
| $2p^6 3p\,^2P^o_{1/2}$ | $ns[1/2]_1,\ nd[3/2]_1$ |
| $2p^6 3p\,^2P^o_{3/2}$ | $ns[3/2]_1,\ nd[1/2]_1$ |
| $2p^6 4p\,^2P^o_{1/2}$ | $ns[1/2]_1,\ nd[3/2]_1$ |
| $2p^6 4p\,^2P^o_{3/2}$ | $ns[3/2]_1,\ nd[1/2]_1$ |
| $2p^6 4f\,^2F^o_{5/2}$ | $nd[1/2]_1,\ ng[3/2]_1$ |
| $2p^6 4f\,^2F^o_{7/2}$ | $nd[3/2]_1,\ ng[1/2]_1$ |
| $2p^6 5p\,^2P^o_{1/2}$ | $ns[1/2]_1,\ nd[3/2]_1$ |
| $2p^6 5p\,^2P^o_{3/2}$ | $ns[3/2]_1,\ nd[1/2]_1$ |
| $2p^6 5f\,^2F^o_{5/2}$ | $nd[1/2]_1,\ ng[3/2]_1$ |
| $2p^6 5f\,^2F^o_{7/2}$ | $nd[3/2]_1,\ ng[1/2]_1$ |

The resonance series are classified using the JLK coupling notation, represented as

$$n_t l_t\, L^{\pi}_{J_t}\, nl[K]_J.$$

Resonance structures are not present beyond the highest target threshold, corresponding to $2p^6 5g\ ^2G_{9/2}$ at 46.42 Ryd. Consequently, the photoionization cross-section exhibits a smooth decrease with increasing photon energy above this threshold.

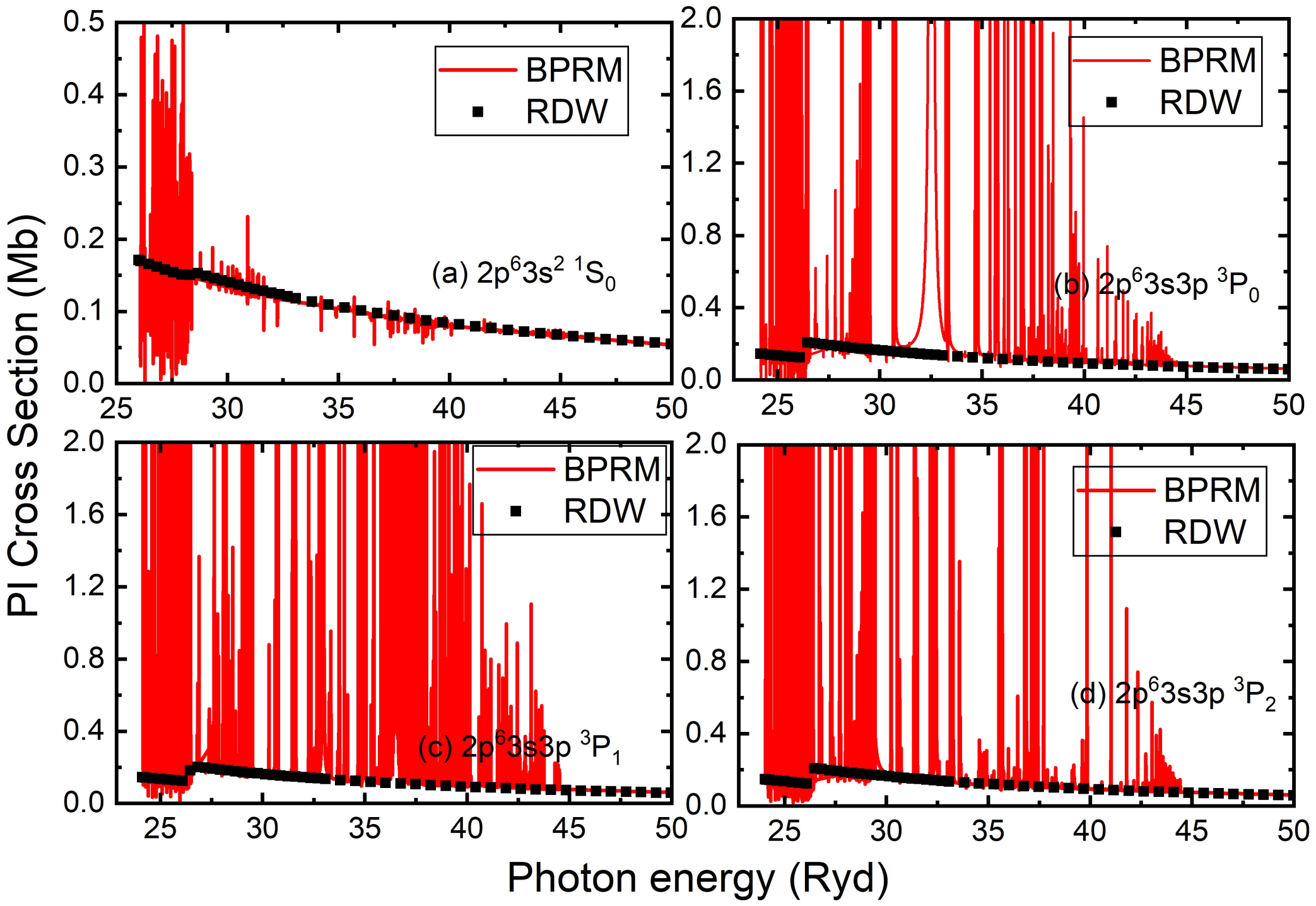

**Figure 3.** Photoionization cross-section for the ground state $1s^2 2s^2 2p^6 3s^2\ ^1S_0$ and first three excited states $2s^2 2p^6 3s3p\ (^3P_0, 1, 2)$ of the Cr XIII ion calculated using the BPRM and RDW approaches.

The photoionization (PI) cross-sections of the excited states $1s^2 2s^2 2p^6 3s3p\ (^3P^o_{0,1,2})$ of Cr XIII, calculated using the Breit–Pauli *R*-matrix (BPRM) and RDW methods, are presented in Figure 3b–d. The cross-sections for all three fine-structure levels exhibit similar resonance patterns arising from multiple Rydberg series that converge to different ionization thresholds associated with the target states included in the close-coupling expansion. The ionization potentials obtained from the BPRM calculations for the $^3P^o_0$, $^3P^o_1$, and $^3P^o_2$ states are 24.1548, 24.1188, and 24.0365 Ry, respectively. These values are in good agreement with the corresponding values recommended by the National Institute of Standards and Technology (NIST), namely 24.2131, 24.1770, and 24.0936 Ry. The relative deviations are only 0.24%, 0.24%, and 0.24%, respectively, demonstrating the high accuracy of the present BPRM calculations. The ionization potentials predicted by the RDW method for the $^3P^o_0$, $^3P^o_1$, and $^3P^o_2$ states are 24.1590, 24.1222, and 24.1076 Ry, respectively. These values also agree well with the NIST-recommended data, with relative deviations of 0.22%, 0.23%, and 0.06%, respectively. The consistency between the BPRM, RDW, and NIST values provides additional confidence in the accuracy of the present theoretical results.

Figure 4 compares the photoionization (PI) cross-sections of the ground state $1s^2 2s^2 2p^6 3s^2\ ^1S_0$ of Ca IX obtained using the Breit–Pauli *R*-matrix (BPRM), Dirac Atomic *R*-matrix Code (DARC), and relativistic distorted-wave (RDW) methods over the photon energy interval of 13–25 Ry. The background cross-sections predicted by the three theoretical approaches are found to be in close agreement throughout the energy range considered, demonstrating the consistency of the present calculations.

The ionization potentials of the ground state obtained from the DARC and RDW calculations are 13.8255 Ry and 13.6899 Ry, respectively. These values compare well with the recommended NIST value of 13.8570 Ry, corresponding to relative deviations of 0.22% and 1.21%, respectively. The close agreement with the NIST data provides additional validation of the accuracy of the present theoretical results.

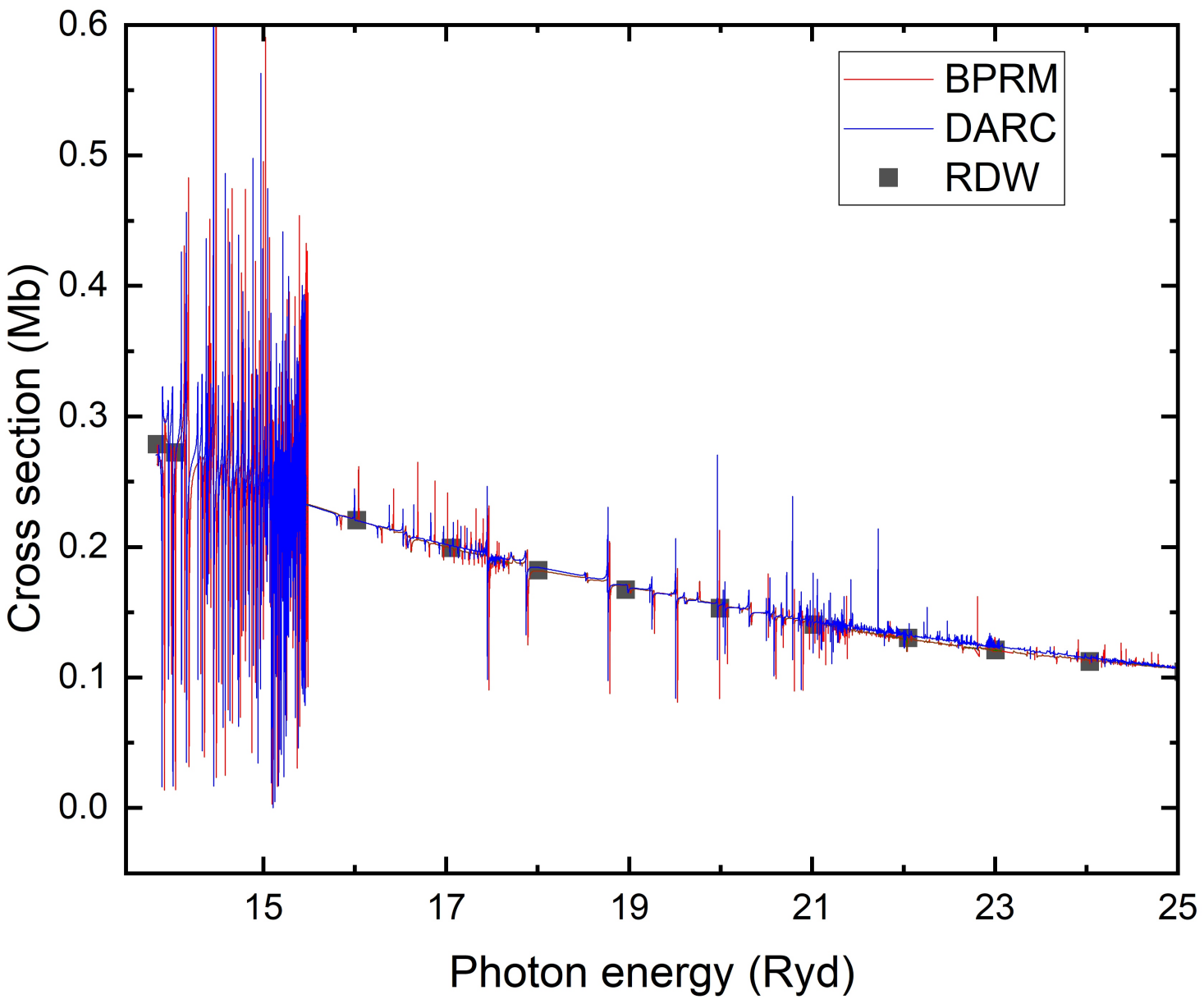

**Figure 4.** Comparison of the BPRM photoionization cross-sections with the DARC and RDW results for the ground state $2p^6 3s^2$ $(^1S_0)$ of the Ca IX ion.

#### 7.1.2. Photoionization Cross-Section of Co XI

To calculate the photoionization cross-section of Co XI by employing BPRM codes described in Section 2.1, we have optimized the radial wave function parameters for $n = 3$ and $n = 4$ orbitals for Co XII. The lowest 41 target levels of Co XII considered in the present calculations arise from the non-relativistic configurations

$$[1s^2 2s^2 2p^6]\, 3s^2 3p^4,\ 3s3p^4 3d,\ \text{and}\ 3s^2 3p^3 3d.$$

A total of 13 even symmetries,

$$^1S^e,\ ^3S^e,\ ^1P^e,\ ^3P^e,\ ^5P^e,\ ^1D^e,\ ^3D^e,\ ^5D^e,\ ^1F^e,\ ^3F^e,\ ^5F^e,\ ^1G^e,\ ^3G^e,$$

and 12 odd symmetries,

$$^1S^o,\ ^3S^o,\ ^5S^o,\ ^1P^o,\ ^3P^o,\ ^1D^o,\ ^3D^o,\ ^5D^o,\ ^1F^o,\ ^3F^o,\ ^1G^o,\ ^3G^o,$$

were included in the photoionization cross-section calculations. These target-state symmetries consist of singlet, triplet, and quintet terms, which couple with the incoming electron to form the $(16 + 1)$-electron system having even- and odd-parity doublet and quartet symmetries.

We have investigated the photoionization process of the ground state $3s^2 3p^5 \left(^2P^o_{3/2}\right)$ and the first excited state $3s^2 3p^5 \left(^2P^o_{1/2}\right)$ of Co XI using the Breit–Pauli *R*-matrix (BPRM) method and the relativistic distorted-wave (RDW) method. In the BPRM calculations, an *R*-matrix radius of 5.00 a.u. was adopted to ensure that all target orbitals were completely enclosed within the inner-region sphere. A fine energy mesh of $10^{-4}$ Ry was employed to accurately resolve the resonance structures in the photoionization cross sections.

Figure 5a compares the photoionization (PI) cross-sections obtained using the BPRM and RDW methods for the ground state over the photon-energy range of 29–50 Ry. The cross-sections calculated using the two independent methods exhibit excellent agreement throughout the entire energy range, demonstrating the consistency and reliability of the present calculations.

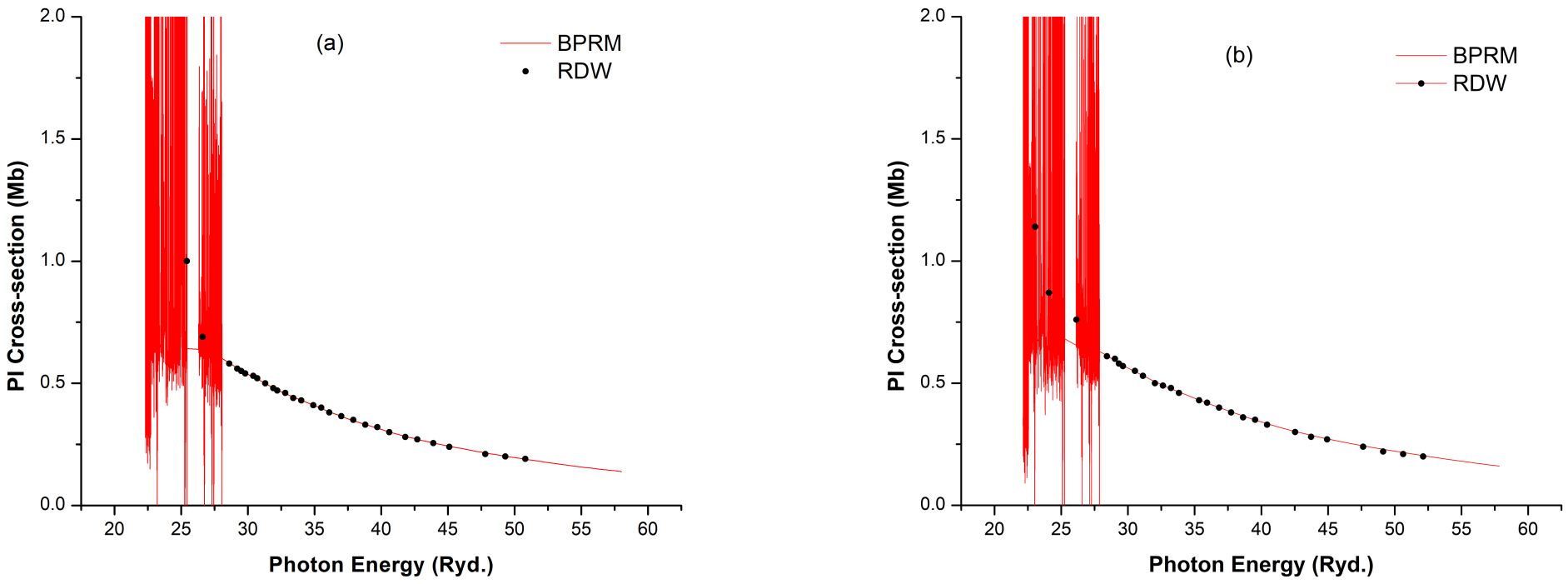

**Figure 5.** Photoionization cross-section for the ground state $1s^22s^22p^63s^23p^5\,{}^2P^o_{3/2}$ (**a**) and first excited state $1s^22s^22p^63s^23p^5\,{}^2P^o_{1/2}$ (**b**) of the Co XI ion calculated using the BPRM and RDW approaches.

The ionization potentials of the ground state of Co XI were calculated to be 22.322 Ry and 22.311 Ry using the BPRM and RDW methods, respectively. These values are in excellent agreement with the recommended NIST value of 22.441 Ry, corresponding to percentage differences of only 0.53% and 0.57%, respectively. The close agreement between the present theoretical results and the available NIST data validates the accuracy of the computational methods employed and confirms their suitability to investigate the photoionization process of Co XI.

The calculated photoionization spectrum exhibits several resonance features arising from excitations to both even- and odd-parity Rydberg series. The resonances associated with the even- and odd-parity target states are observed in the photon-energy ranges of 22.322–23.229 Ry and 25.182–28.063 Ry, respectively. These resonance series converge to the thresholds corresponding to the target configurations

$$3s^23p^4\left({}^3P_0\right)\left\{ns[0]_{1/2}, nd[2]_{3/2,5/2}\right\},$$

$$3s^23p^4\left({}^3P_1\right)\left\{ns[1]_{1/2,3/2}, nd[1]_{1/2}, nd[2]_{3/2,5/2}, nd[3]_{5/2}, ng[3]_{5/2}\right\},$$

and

$$3s^23p^4\left({}^1D_2\right)\left\{ns[2]_{3/2,5/2}, nd[1]_{1/2,3/2}, nd[2]_{3/2,5/2}, nd[3]_{5/2}, ng[2]_{3/2,5/2}, ng[3]_{5/2}\right\},$$

etc.

Figure 5b compares the PI cross-sections of the first excited state obtained using the BPRM and RDW methods over the photon-energy range of 29–55 Ry. The ionization potentials of the first excited state of Co XI were calculated to be 22.141 Ry and 22.134 Ry using the BPRM and RDW methods, respectively. These values agree well with the NIST ionization potential value of 22.264 Ry, corresponding to percentage differences of only 0.55% and 0.58%, respectively. The excellent agreement between the BPRM, RDW, and NIST results provides additional confidence in the accuracy of the present theoretical calculations.

Furthermore, no resonance structures are observed above the highest target threshold, located at 28.063 Ry for the ground state and 27.882 Ry for the first excited state. Consequently, the photoionization cross-sections for both states decrease smoothly with increasing photon energy beyond these thresholds.

### 7.1.3. Photoionization of Fe Ions: Fe XVI

As a continuation of the RMOP project [8–11,13], and using OP BPRM codes (Figure 1), we present in Figure 6 the photoionization cross-sections of the ground state $^2S$ of Fe XVI. Due to the complexity of BPRM calculations with a large number of core fine structure levels, preliminary calculations are first carried out in LS coupling (e.g., [9,11]). The study has been carried out as part of the RMOP series for obtaining accurate iron opacities. The close-coupling wavefunction expansion for Fe XVI included 61 LS states from shells

n = 3,4,5 of the core ion Fe XVII pointed to by the red arrows in the figure. The positions of the arrows correspond to the highest states of n = 3,4,5. We observe the enhancement of the cross-section background at the core excited state $^1P^o$ due to a strong dipole-allowed transition of the core ground state $^1S$. Beyond n = 3 excitations, the resonances weaken and **merge** almost into the background beyond n = 4 excitations. These indicate convergence of resonances at higher n.

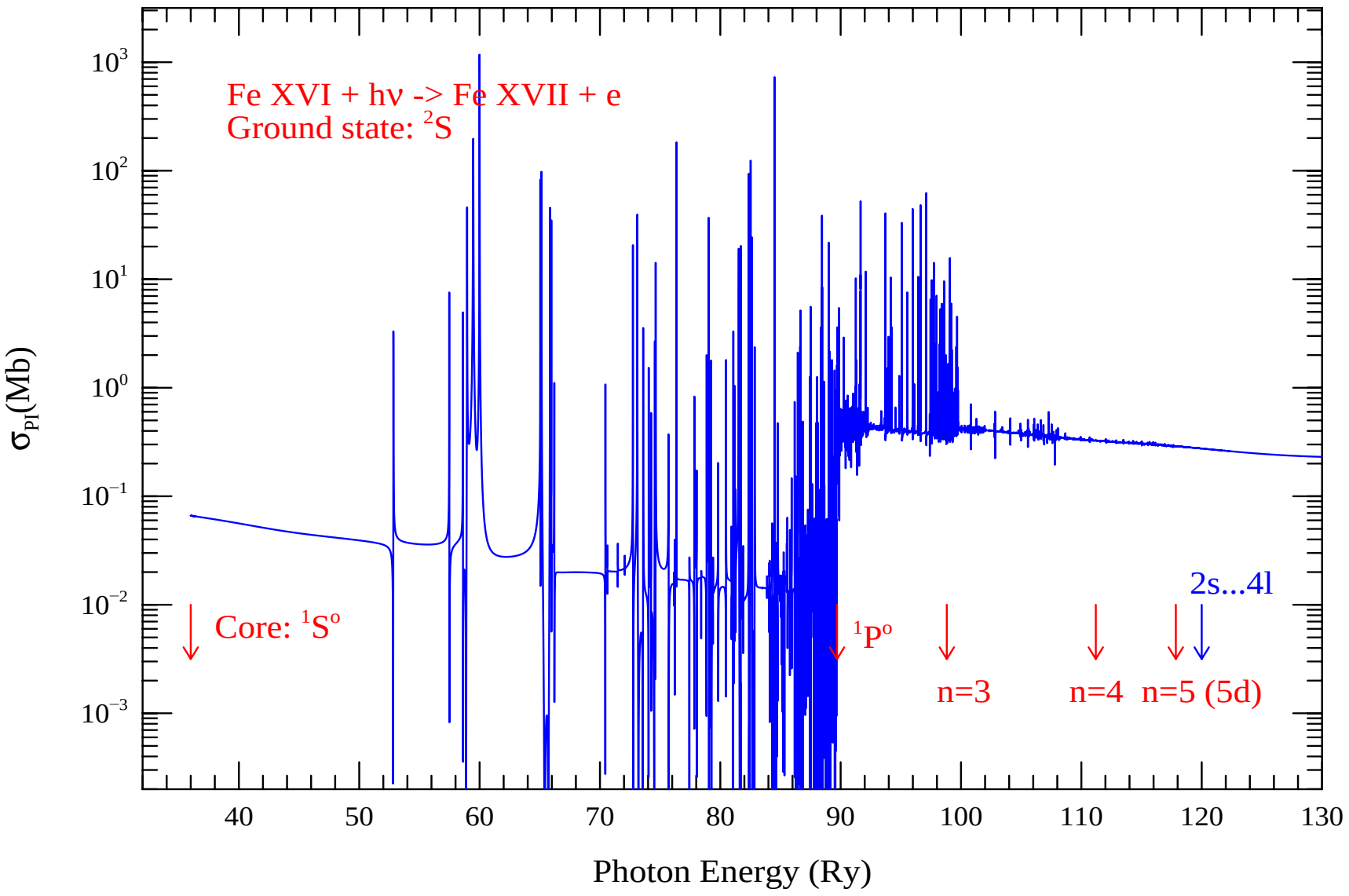

**Figure 6.** Photoionization cross-section for the ground state of Fe XVI $1s^22s^22p^63s\ (^2S)$.

### *7.2. Unified Electron–Ion Recombination*

The R-matrix close-coupling methodology has been extended to obtain unified (e + ion) recombination cross-sections and rate coefficients [54–56]. The unification entails an ab initio and self-consistent treatment of two processes, radiative recombination (RR) and dielectronic recombination (DR), both of which naturally occur together but are considered separately in simpler approximations (e.g., [57]). The unified method employs photoionization cross-sections calculated using BPRM codes (Figure 1), followed by a detailed balance scheme to calculate photo-recombination (PR) cross-sections. These are then complemented by calculations for DR collision strengths, also computed with the same wavefunction expansion as the PR cross-sections, to obtain total unified cross-sections. Results have been reported for a large number of ions, and data archived in the database [51]. As an exemplar, new calculations for many other ions are in progress, as shown in Figure 7 for the Maxwellian-averaged rate coefficient for Ar XVII.

### *7.3. Electron Impact Excitation*

Results in this section pertain to R-matrix calculations and applications to determine densities, temperatures, abundances, and other quantities in astrophysical sources.

#### 7.3.1. Collision Strengths and Line Ratios for Mn III: Abundances and Galactic Chemical Evolution

As a continuation of IP work, we are studying Fe-group elements with larger eigenfunction expansions for target ions. Extending our previous work on Mn III [47], which reported the collision strengths and the line ratios $R_1$–$R_4$, we present here a new potential diagnostic near-infrared line ratio. Collision strengths for electron impact excitation of Mn III ($Mn^{2+}$) were computed using the Breit–Pauli R-matrix (BPRM) method [47]. The close-coupling expansion included 38 fine-structure levels dominated by the ground con-figuration $[Ar]3d^5$ and the first excited configuration of the same parity $[Ar]3d^44s$ obtained from SUPERSTRUCTURE calculations, with energies in good agreement with NIST values to within 1–5%. Collision strengths $\Omega$ were obtained for all 703 transitions among these levels over an electron energy range up to 2.2 Ry. Energy levels of Mn III were also computed using the Flexible Atomic Code (FAC) [35], which is based on the distorted-wave (DW) approximation, and were found to be in good agreement with both the NIST values and the SUPERSTRUCTURE results.

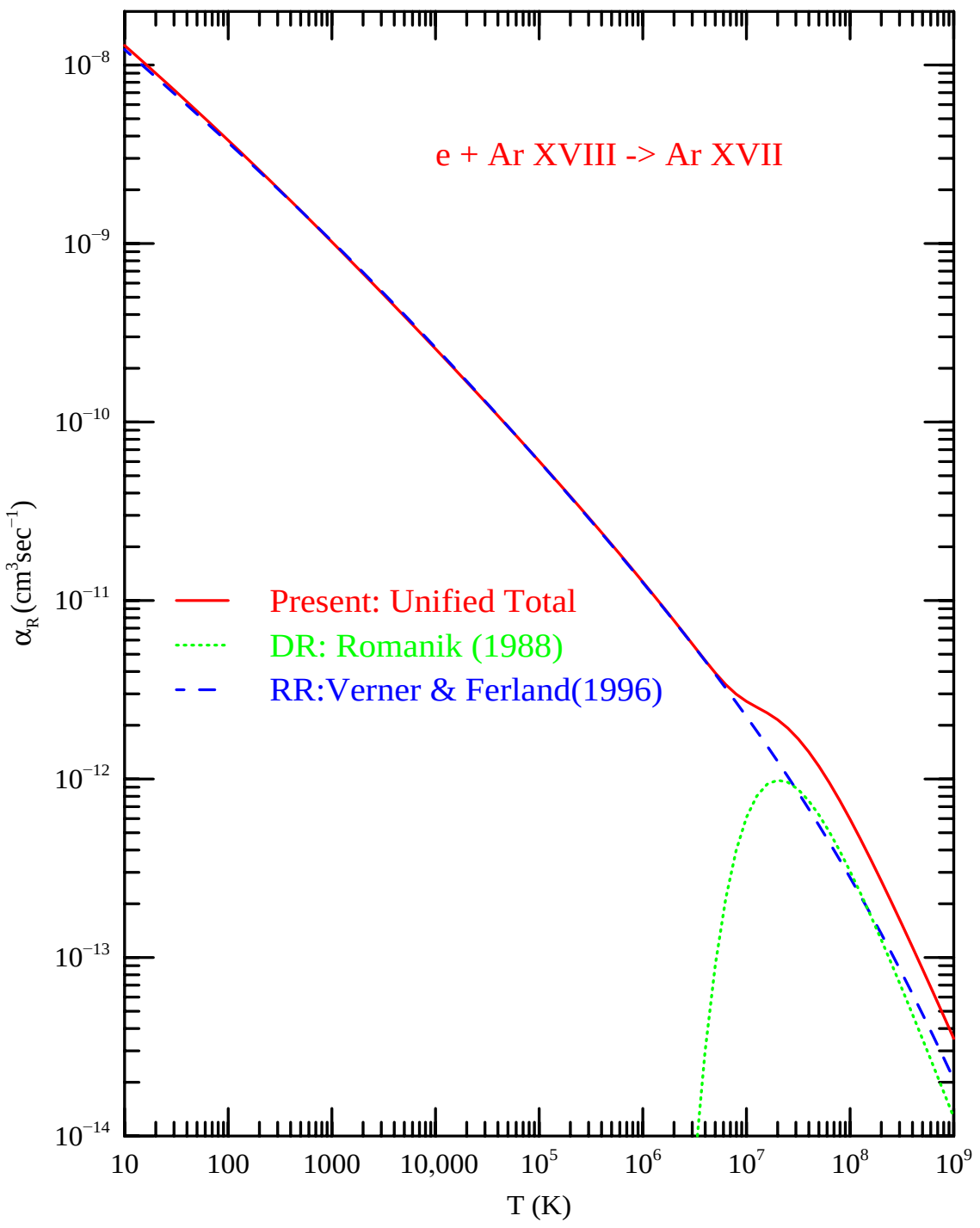

**Figure 7.** Unified (e + ion) recombination rate coefficients for He-like Ar XVII, as compared to results for independent treatment of radiative recombination (RR) and dielectronic recombination (DR). The relative magnitude and extent of RR and DR treated in separate approximations is shown. The separate RR and DR rates are from Verner & Ferland [58] and Romanik [59], respectively.

Work is currently underway to compute collision strengths for Mn III using the same code, for comparison with the BPRM R-matrix results. Fe-group elements such as Mn and Fe are produced in explosive supernova nucleosynthesis, but with markedly different production histories: manganese, an odd-*Z* element, is synthesized more efficiently in the neutron-rich environments of Type Ia supernovae (SNe Ia) than in core-collapse Type II supernovae (SNe II), which instead proceed from short-lived massive-star progenitors, and because SNe Ia progenitors evolve on much longer (Gyr) timescales than the Myr lifetimes of massive SNe II progenitors, the Mn/Fe abundance ratio increases with time (or with Fe/H) as the relative contribution of SNe Ia grows, making Mn/Fe a sensitive chronometer of galactic chemical evolution and star-formation history. While Mn abundances have traditionally been inferred from neutral Mn I absorption lines in stellar atmospheres, emission lines from ionized Mn have not previously been used as plasma diagnostics, so forbidden [Mn III] lines in the NUV/optical/near-IR, several of which are now within reach of JWST, offer a complementary route to determining the Mn/Fe ratio directly from nebular emission in H II regions and supernova remnants.

To this end, using the Maxwellian-averaged effective collision strengths $\Upsilon_{ij}(T_e)$, computed at $T_e$ = 2500–40,000 K characteristic of H II regions, a collisional-radiative (CR) model was constructed with the SPECTRA code to obtain level populations and line emissivity ratios as functions of electron density $N_e$ and temperature $T_e$. Figure 8a presents the forbidden-line emissivity ratio $I(8200\,\text{Å})/I(8068\,\text{Å})$, corresponding to the $^2F_{5/2} - {}^4P_{5/2}$ and $^2D_{3/2} - {}^4P_{5/2}$ transitions of Mn III, whose underlying collision strengths—shown in Figure 8b,c—exhibit dense Rydberg resonance structures below $\sim$2.3 Ry. Both transitions share the same lower level ($^4P_{5/2}$) and originate from upper levels closely spaced in energy ($^2F_{5/2}$ and $^2D_{3/2}$, separated by only about 0.002 Ry), favoring efficient collisional mixing between the two upper levels at high electron density: as shown in panel (a), the ratio increases monotonically by roughly 70% over the range $6 \times 10^4 \lesssim N_e \lesssim 10^7\,\text{cm}^{-3}$, before flattening toward a density-independent, collisionally dominated regime at the highest densities, with a moderate temperature dependence also present as the ratio decreases systematically with increasing $T_e$, indicating that this line pair provides a useful combined density–temperature diagnostic in the near-infrared ($\sim$0.82 μm), complementing the pure density and temperature diagnostics $R_1$–$R_4$ presented in [47] for other Mn III transitions and accessible to both ground-based and JWST near-infrared spectroscopy of H II regions and supernova remnants where Mn III emission may be detected.

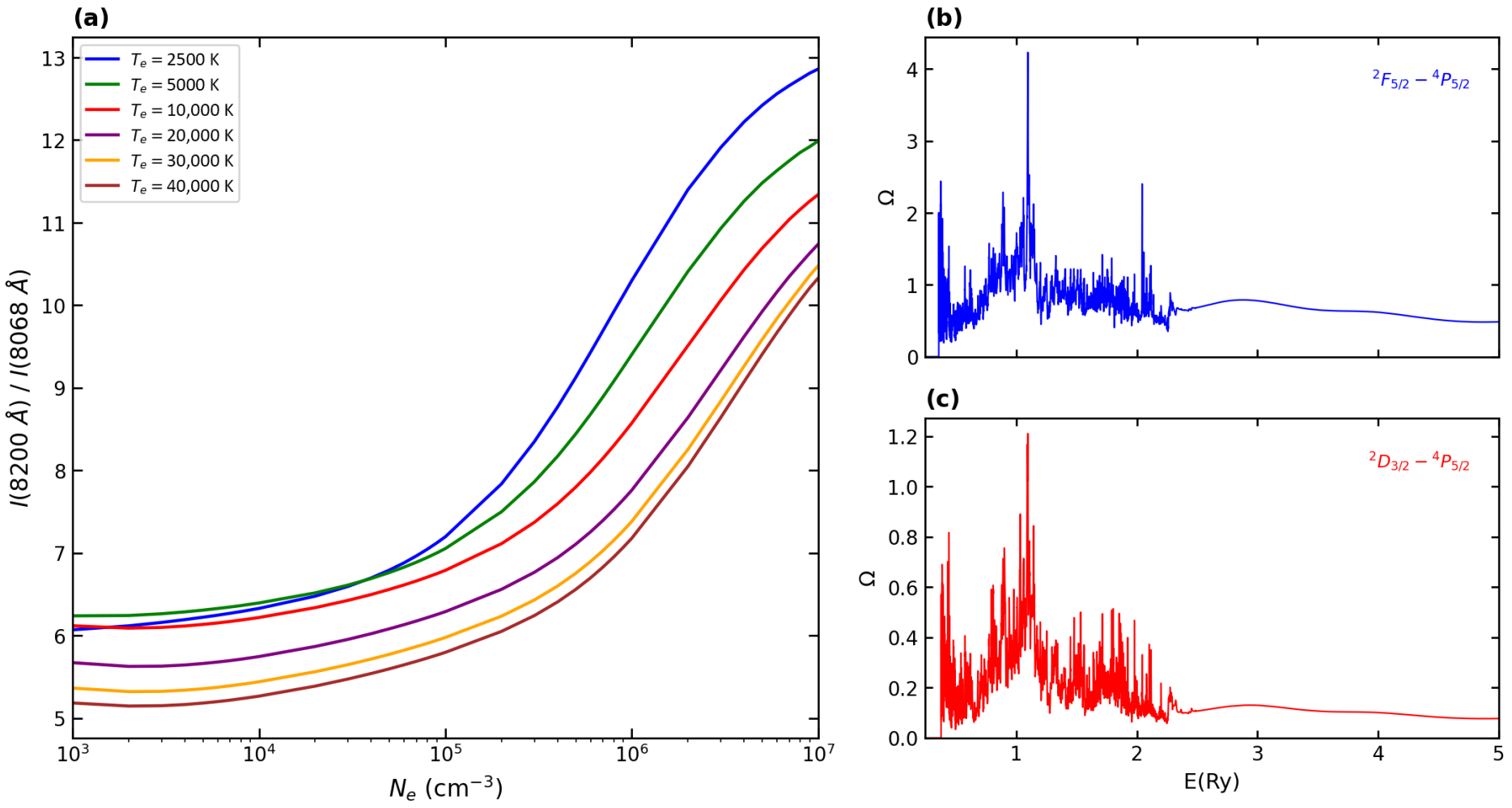

**Figure 8.** (**a**) Mn III forbidden-line emissivity ratio $I(8200\,\text{Å})/I(8068\,\text{Å})$ as a function of electron density $N_\text{e}$ at $T_\text{e}$ = 2500, 5000, 10,000, 20,000, 30,000, and 40,000 K. The ratio corresponds to the $^2F_{5/2} - {}^4P_{5/2}$ (8200 Å) and $^2D_{3/2} - {}^4P_{5/2}$ (8068 Å) transitions, which share the common lower level $^4P_{5/2}$. (**b**) Collision strength $\Omega$ for the $^2F_{5/2} - {}^4P_{5/2}$ transition as a function of electron energy $E$ (Ry). (**c**) Collision strength $\Omega$ for the $^2D_{3/2} - {}^4P_{5/2}$ transition as a function of electron energy $E$ (Ry).

#### 7.3.2. Electron Impact Excitation of P III: Extraterrestrial Lifeforms?

As the backbone element of DNA, comprised mainly of H, C, N, O compounds, Phosphorus is an essential biogenic element for life on Earth [46]. Consequently, it is of considerable astrobiological as well as astrophysical significance [60,61]. However, its abundance in the Solar System is relatively low compared with the neighboring even-(Z) elements in the first three periods of the periodic table. In recent years, there has been growing interest in the search for exoplanets that may potentially host life. Astronomers are engaged in recording and analyzing photons from outer space that can give an indication of biosignatures in exoplanetary atmospheres. The abundance of phosphorus is considered to be an important factor for the search for DNA-based extraterrestrial life. Accurate determination of the phosphorus abundance in astrophysical environments requires reliable atomic data for its various ionization stages, particularly the low-ionization stages that are commonly present in photoionized plasmas. Despite their importance, there is a paucity of accurate radiative and electron-impact excitation data for phosphorus ions. This lack of atomic data limits the reliability of spectral diagnostics and abundance determinations. In the present work, we present Breit–Pauli R-matrix calculations of electron-impact colli-sion strengths for astrophysically important $3s^23p\ (^2P^o_{1/2}) \rightarrow 3s^23d\ (^2D_{3/2}), 3s^24s\ (^2S_{1/2})$ and $3s^24p\ (^2P^o_{1/2})$ transitions in P III.

Figure 9 illustrates the collision strength $(\Omega)$ calculated using the Breit–Pauli R-matrix method for the electron-impact excitation for allowed $3s^23p\ (^2P^o_{1/2}) \rightarrow 3s^23d\ (^2D_{3/2})$, $3s^24s\ (^2S_{1/2})$ and forbidden $3s^23p\ (^2P^o_{1/2}) \rightarrow 3s^24p\ (^2P^o_{1/2})$ transitions in P III as a function of incident electron energy. The present work extends our earlier investigation of electron-impact excitation in P III [62] to additional astrophysically important transitions, including excited levels. In the near-threshold region, the collision strengths exhibit considerable autoionizing features, arising from channel coupling in the close-coupling R-matrix calculation. A substantial enhancement in collision strength is observed, particularly in the energy range between 0.05 and 0.01 Ryd for allowed transitions, and there are several broad resonances extending approximately from 0.05 to 0.65 Ry in the forbidden transition. The collision strengths become progressively smoother at higher energies. At energies higher than 0.4 Ryd, the optically allowed $3s^23p\,^2P^o_{1/2} - 3s^23d\,^2D_{3/2}$ transition has a substantially larger background collision strength than other transitions. The resonance structures disappear, and the collision strength approaches a smooth background dominated by direct electron-impact excitation. The background of collision strength increases with incident electron energy in agreement with the Coulomb–Bethe form $(\Omega \sim a \ln E)$, where a is related to the dipole oscillator strength [5]. This behavior of increasing background of $\Omega$ is characteristic of the optically allowed electric dipole (E1) transitions.

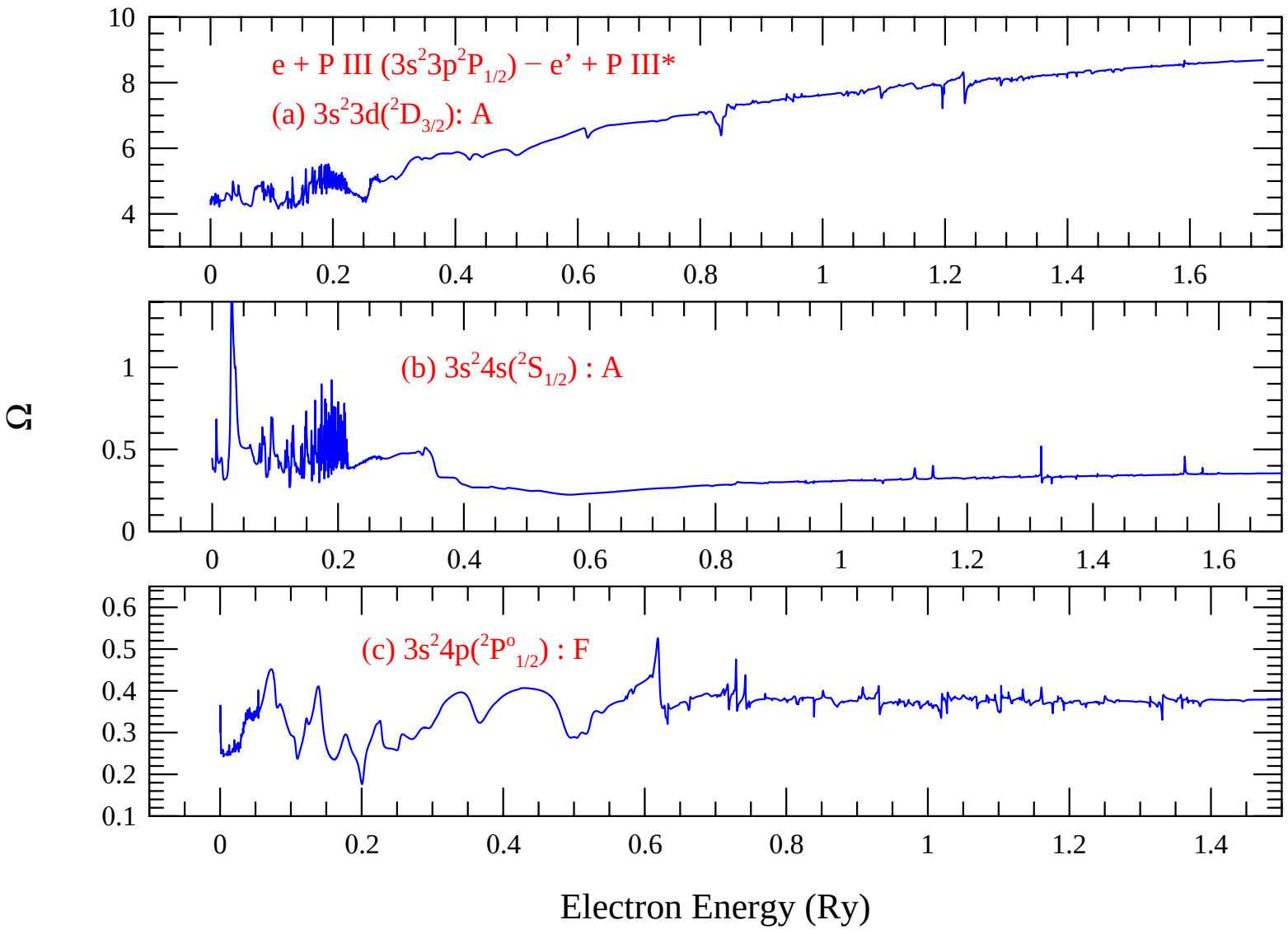

**Figure 9.** Collision strengths ($\Omega$) for the $3s^23p; (^2P^o_{1/2}) \rightarrow 3s^23d; (^2D_{3/2})$, $3s^24s; (^2S_{1/2})$, and $3s^24p; (^2P^o_{1/2})$ transitions in P III, calculated using the Breit–Pauli *R*-matrix method.

### *7.4. Plasma Effects*

In this section, we demonstrate effects of the plasma environment on atomic cross sections.

#### 7.4.1. Photo-Recombination Cross-Section of Fe XXV Ion in Dense Plasma

The plasma environment is incorporated through the analytical plasma screening (APS) potential of Li and Rosmej [63], which depends on the electron density and temperature. The APS potential modifies the atomic Hamiltonian and, consequently, the bound and continuum wavefunctions used in the RDW calculations. Thus, the temperature dependence of the PI and PR cross-sections arises through the plasma-screened wavefunctions rather than through thermal averaging. For Figure 10, $n_e = 5 \times 10^{24}\ \mathrm{cm}^{-3}$ and $T_e = 200$ eV were used. Figure 10 presents the photorecombination (PR) cross-sections of the ground state $1s^2\,{}^1S_0$ of He-like Fe XXV for the $1s^22s\,{}^2S_{1/2}$ and $1s^22p\,{}^2P_{1/2}$ channels, respectively, for the isolated case and under the specified plasma conditions. The calculations were performed using the RDW approach. In both cases, the PR cross-section attains its maximum value at low incident electron energies and decreases rapidly with increasing electron energy. A pronounced rise is observed near the K-shell recombination threshold, followed by a gradual decline at higher energies. Comparison of the isolated-ion and plasma results reveals that plasma screening produces a slight modification of the PR cross-section, while the overall energy dependence remains nearly unchanged. As highlighted in the inset of Figure 10a, the plasma result exhibits a small enhancement relative to the isolated-ion result near the K-shell recombination threshold. This behavior arises from modifications of the bound and continuum electron wavefunctions caused by the plasma-screened potential, which influence the radiative recombination transition matrix elements.

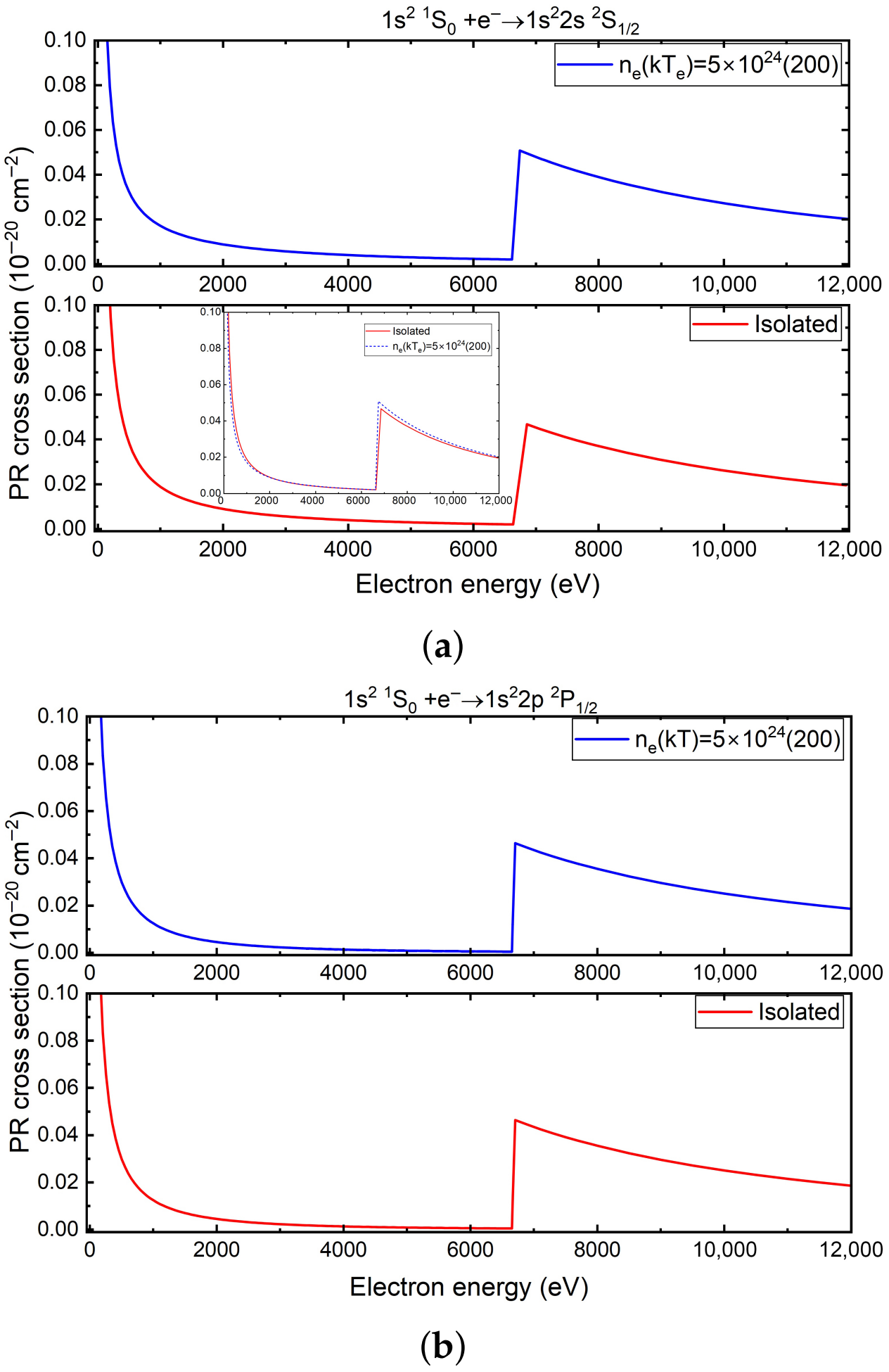

**Figure 10.** Photorecombination (PR) cross-sections of the ground state $1s^2\,{}^1S_0$ of He-like Fe XXV for recombination into the $1s^22s\,{}^2S_{1/2}$ and $1s^22p\,{}^2P_{1/2}$ states, calculated using the RDW approach for the isolated-ion case and under plasma conditions ($n_e = 5 \times 10^{24}$ $cm^{-3}$, $T_e = 200$ eV). The inset shows an enlarged comparison of the isolated-ion and plasma results near the K-shell recombination threshold. The horizontal axis represents the incident electron energy.

#### 7.4.2. Plasma Broadening of Autoionizing Resonances

Extending previous work on O VI and O VII [12], we present plasma-broadened cross-sections at the two isotherms of the Sandia Z experiments [41,64].

Plasma broadening of autoionizing resonances is incorporated following the treatment of RMOP III [10]. Four broadening mechanisms are incorporated: electron-impact (collisional), Stark (ion-microfield), thermal Doppler, and free-free (inverse bremsstrahlung).

Strictly, the mathematical approximation for Doppler broadening is a Gaussian profile, and for collisional broadening it is a Lorentzian function, and the convolution over the two is a Voigt function. However, the quasi-static Stark broadening is not represented by either function and depends on ion charge and plasma conditions, and free-free contributions are usually approximated by simple expressions [10]. In addition, at the plasma conditions considered here ($T \sim 10^6$ K, $N_e = 10^{22}$–$10^{23}$ cm$^{-3}$), electron-impact broadening dominates the total width by about an order of magnitude over the Doppler contribution, and is higher than the Stark broadening [10]. Finally, the intrinsic autoionization profile is asymmetric and varies greatly according to quantum interference due to channel coupling in R-matrix calculations. Therefore, we approximate the total plasma broadening of autoionizing resonances by a Lorentzian functional by directly adding all contributions as the net profile with a single FWHM value given as

$$\Gamma(\omega; T, N_e) = \Gamma_c(\omega; T, N_e) + \Gamma_s(\omega; T, N_e) + \Gamma_d(\omega; T) + \Gamma_{ff}(\omega; T, N_e), \tag{13}$$

with $\Gamma_c$, $\Gamma_s$, $\Gamma_d$, and $\Gamma_{ff}$ the collisional, Stark, Doppler, and free-free widths, respectively. We note that this Lorentzian approximation is justified only at the higher densities shown in Figure 11, where electron-impact broadening dominates the total width. At lower densities, the Doppler width, which does not depend on density, becomes comparable to or larger than the collisional width, so the profile is not strictly Lorentzian. However, the total width in that regime is small relative to the resonance structure, and the broadened cross-section closely follows the unbroadened one.

Figure 11 shows plasma-broadened photoionization cross sections for O VI and O VII at $T = 1.78 \times 10^6$ K and $2.11 \times 10^6$ K across electron densities $N_e = 10^{18}$–$10^{24}$ cm$^{-3}$. At low density the broadened cross-section tracks the unbroadened resonance structure closely; as $N_e$ increases, autoionizing resonances broaden and merge into the continuum, raising the background cross-section by up to an order of magnitude at the highest densities shown.

The density at which resonances fully dissolve differs between the two ions, reflecting differences in resonance width and spacing in each. This behavior is consistent with the broadening trends found for O VI and O VII individually in RMOP-V [12], and for Fe ions in RMOP-III [10], underscoring that resonance dissolution with increasing density is a general feature of HED plasma broadening across ion species.

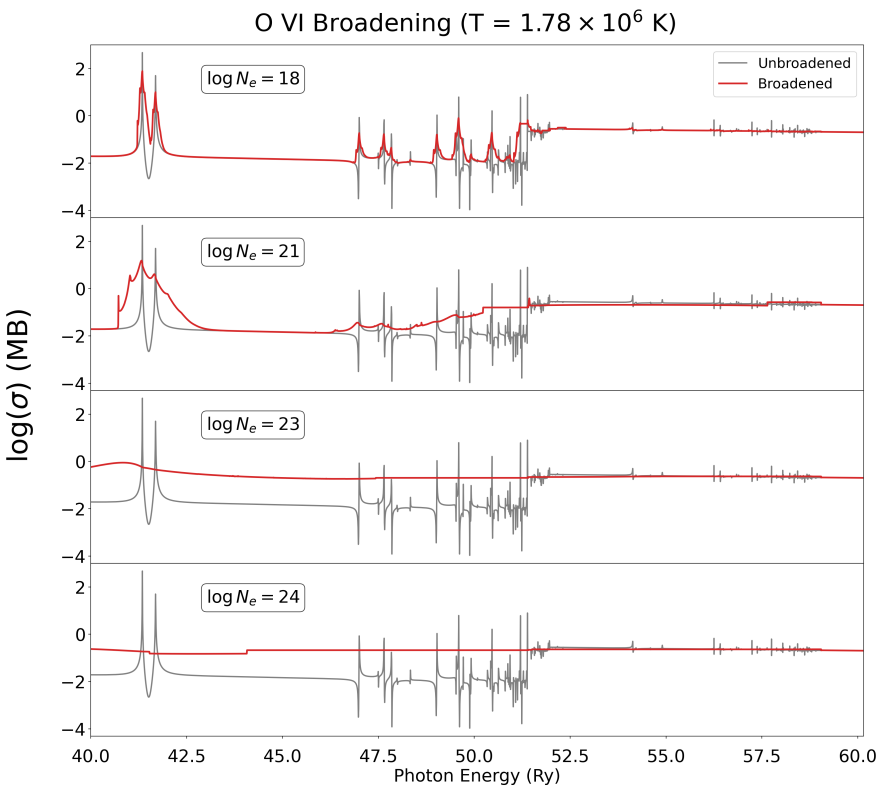

(**a**)

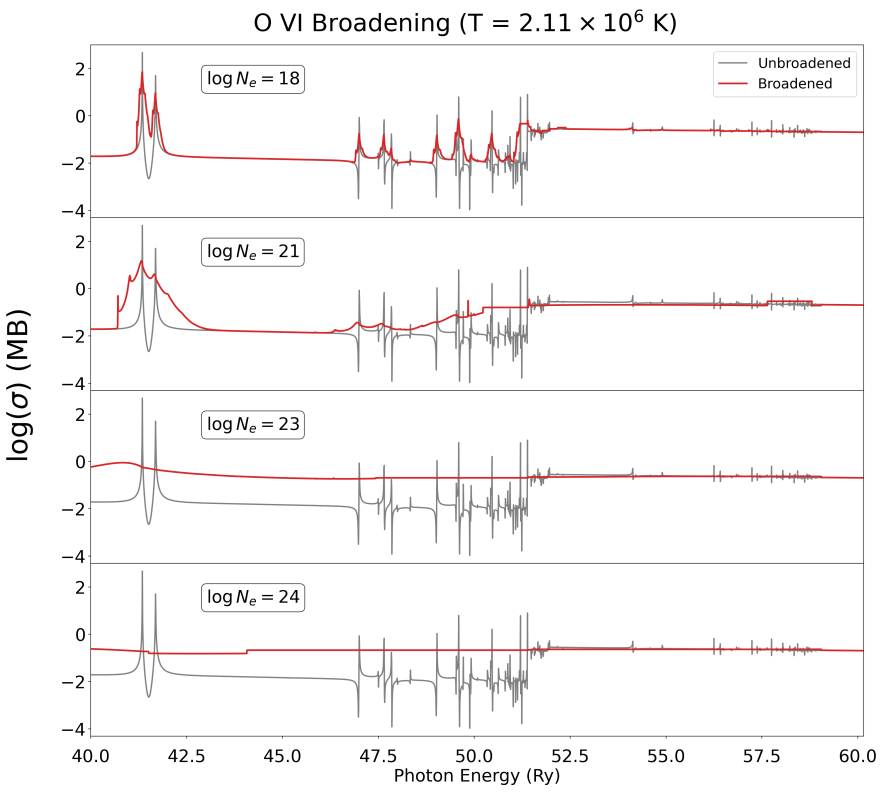

(**b**)

**Figure 11.** *Cont.*

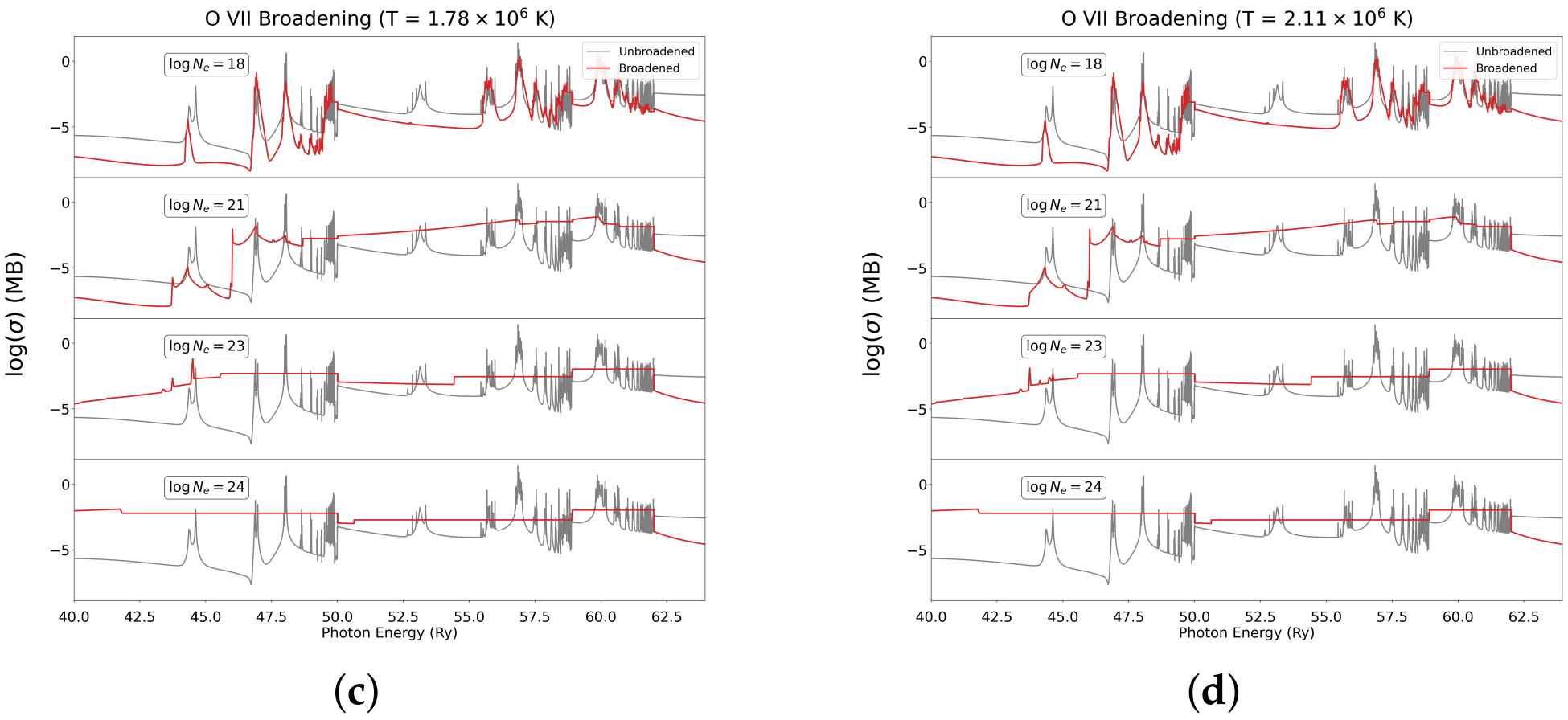

**Figure 11.** Plasma broadening of the O VI and O VII photoionization cross-sections as a function of electron density $N_e$ at two representative isotherms corresponding to a recent experiment at the Sandia Z-machine [64], as well as the earlier one [41], respectively at lower and higher temperatures: (**a**) O VI at $T = 1.78 \times 10^6$ K; (**b**) O VI at $T = 2.11 \times 10^6$ K; (**c**) O VII at $T = 1.78 \times 10^6$ K; (**d**) O VII at $T = 2.11 \times 10^6$ K. Gray curves show the unbroadened cross-section; red curves show the broadened cross-section. Each panel stack spans from $\log N_e = 18$ up to the density at which resonance structure is fully flattened into the continuum.

#### 7.4.3. Electron Impact Excitation Collision Strength of Fe XXV Ion in Dense Plasma

Figure 12 presents the collision strengths obtained with the RDW method by incorporating the APS potential of Li and Rosmej [63] for the $1s^2\,{}^1S_0 \rightarrow 1s2p\,{}^3P_0$ and $1s^2\,{}^1S_0 \rightarrow 1s2p\,{}^1P_1$ transitions of He-like Fe XXV for isolated and plasma conditions. Plasma calculations were carried out for $kT_e = 200$ eV at electron densities of $10^{23}$ and $10^{24}$ $cm^{-3}$. For the $1s^2\,{}^1S_0 \rightarrow 1s2p\,{}^3P_0$ transition, the collision strength decreases monotonically with increasing incident electron energy throughout the energy interval considered. A small increase in the collision strength is observed with the increased plasma density, and this increase becomes slightly more noticeable as the electron density rises. In contrast, the $1s^2\,{}^1S_0 \rightarrow 1s2p\,{}^1P_1$ transition displays the opposite energy dependence, with the collision strength increasing with electron energy. In previous work, Yang et al. [65] experimentally investigated the electron-impact ionization cross-sections of Fe XXV, providing important experimental benchmarks for collision processes of the Fe XXV ion. Unlike the previous case, plasma screening leads to a reduction in the collision strength, and the reduction is largest at the higher electron density. The different responses of these two transitions indicate that the plasma environment does not affect all excitation channels uniformly; instead, its influence depends on the characteristics of the individual transition.

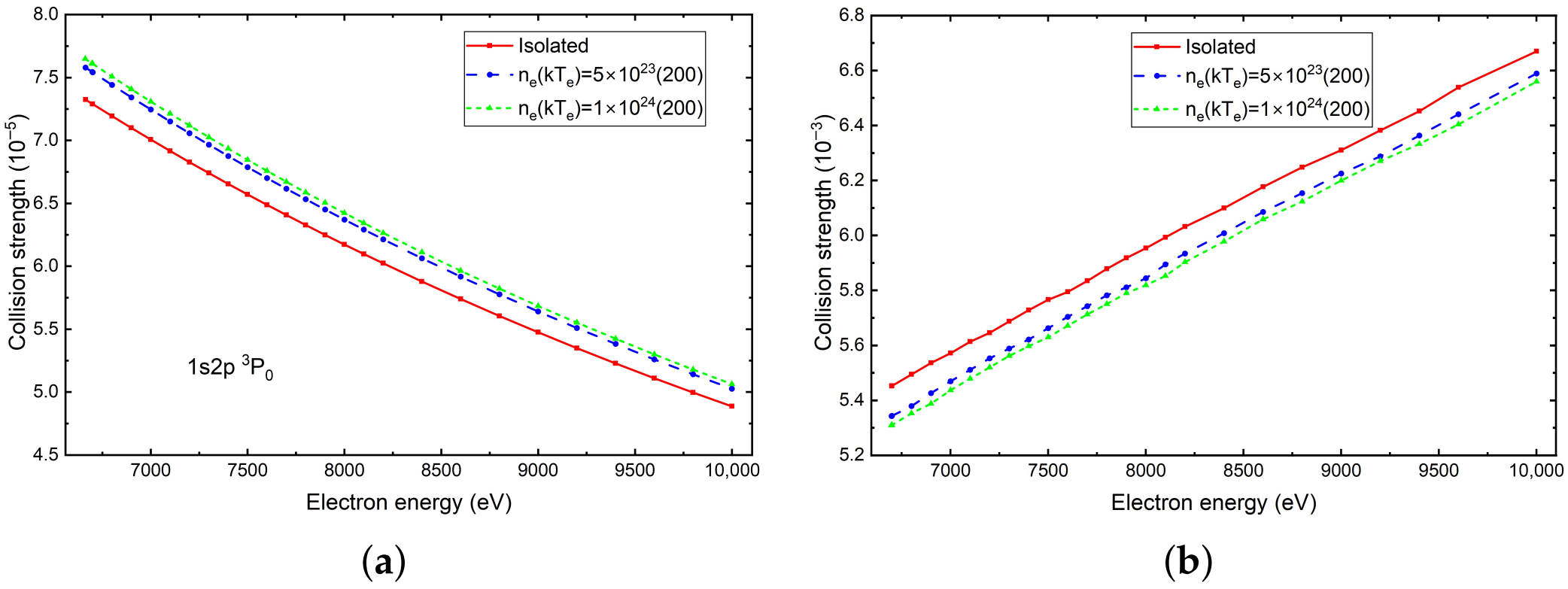

**Figure 12.** Collision strengths calculated using the RDW approach for the transitions (**a**) $1s^2\,{}^1S_0 \rightarrow 1s2p\,{}^3P_0$ and (**b**) $1s^2\,{}^1S_0 \rightarrow 1s2p\,{}^1P_1$ of the He-like Fe XXV ion.

### *7.5. Plasma Diagnostics and Applications*

In this section we present a sample of potential applications to astrophysical and laboratory sources with atomic parameters calculated mainly using the R-matrix method.

#### 7.5.1. Little Red Dots: Active Galactic Nuclei?

The Little Red Dots (LRDs) [66] represent a mysterious population of compact red sources recently discovered by the James Webb Space Telescope (JWST) [67]. While their exact nature is still a matter of ongoing debate, the leading hypothesis suggests they are heavily obscured active galactic nuclei (AGNs). However, LRDs are typically missing the signatures typical of AGNs: the strong X-ray signatures and the distinct variability. To resolve this discrepancy, it has been proposed that these AGNs are cocooned in dense gas, obscuring them [68,69]. We are seeking to establish this theory further by utilizing [OII], [SII], and [OIII] emission-line ratios to compare these LRDs against both standard AGNs and typical starburst H II regions. Future work will incorporate [FeII] to further uncover if LRDs truly are AGNs. Using the SPECTRA code, we constructed diagnostic physical conditions of LRDs derived from atomic emission line modeling.

Irony [70] and GLIMPSED-329380 [71] are the LRDs that were picked out to compare with this atomic emission line modeling. Irony is only seen on the first plot, as its temperature is $T_e \approx 30,000$ K and falls outside the upper bounds of Figure 13b. Together, these diagnostics highlight the extremely high-density and high-temperature environments, characteristic of an obscured active galactic nucleus (AGN) powering these LRDs, distinguishing them from standard H II regions.

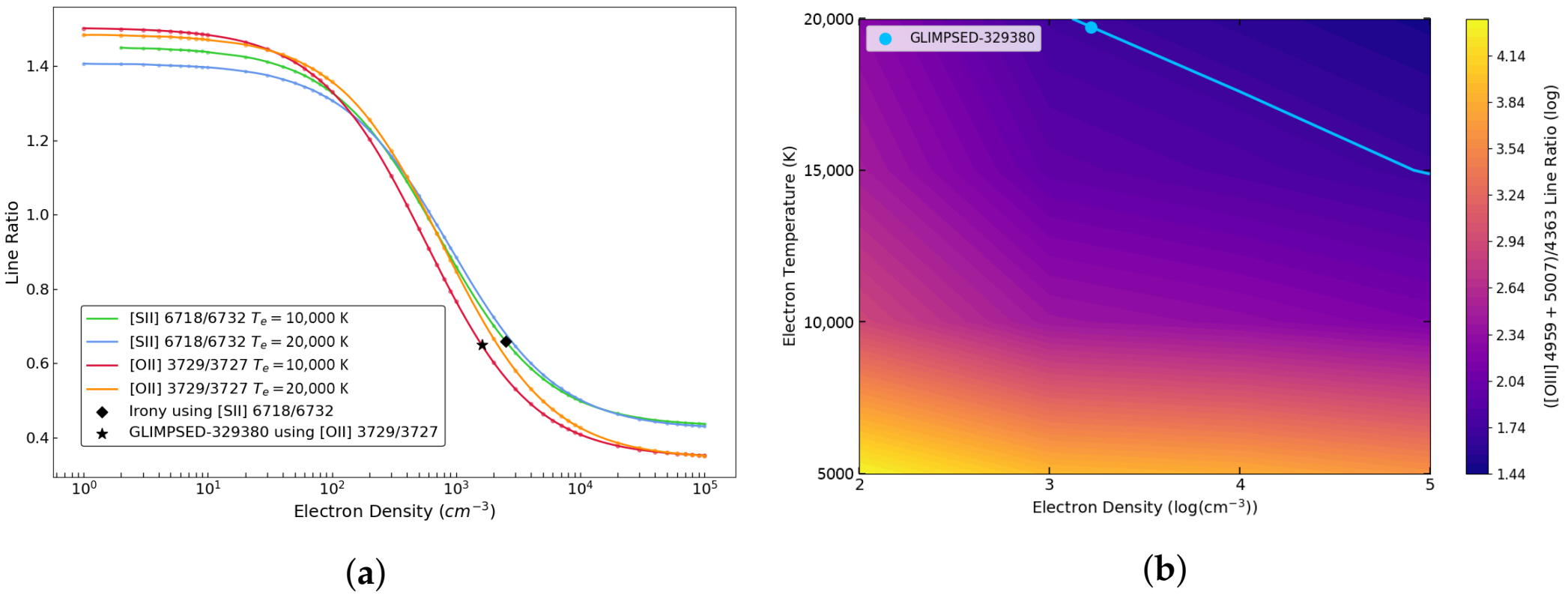

**Figure 13.** (**a**) Density-dependent line ratios of [S II] $\lambda\lambda 6716, 6731$ and [O II] $\lambda\lambda 3726, 3729$ modeled at electron temperatures of $T_e = 10,000$ K and $20,000$ K using the SPECTRA code. (**b**) Electron temperature–density contour grid tracking the [O III] $(\lambda 4959 + \lambda 5007)/\lambda 4363$ emission line ratio.

#### 7.5.2. Determine Oxygen Abundance of Astronomical Object Using R-Matrix Atomic Data

For accurately estimating the oxygen abundance of H II regions in galaxies, [OII], [SII], and [OIII] line ratios play an important role. Applying a CR model or a collisional-radiative-recombination (CRR) model, with the addition of a recombination rate coefficient contribution also available from the R-matrix method, the SPECTRA code can calculate the relation between electron density, electron temperature, and line ratios, which can further determine the oxygen abundance. Ref. [50] has done a systematic analysis of 44 galaxies observed by JWST/VLT/Keck to estimate the oxygen abundance of each galaxy and established a preliminary result of a slow oxygen enrichment from z $\approx 10$ to the current age with a best-fit result of $[12 + \log(O/H)]$ from 7.50 to 8.25, as shown by circles and plus signs in Figure 14b.

Extending previous work [50], here we analyzed two new JWST objects to estimate their oxygen abundance, one LRD at $z = 0.1006$ (LRD J1025+1402) [72] and one star-forming galaxy at $z = 6.81$ (COS-2987) [73], with the line flux data coming from these two papers [72,73]. We use the [SII] $\lambda$ 6718/ $\lambda$ 6732 line ratio to determine the electron density of LRD J1025+1402 and [OII] $\lambda$ 3729/ $\lambda$ 3726 (COS-2987) to determine the electron density of COS-2987, using the SPECTRA code, as shown by the vertical dashed lines in Figure 14a. Then, the [OIII] $\lambda$ 5007/ $\lambda$ 4363 line ratio was used to determine the electron temperature of both of the galaxies, as shown in the contours in Figure 14a. The oxygen abundance is determined by the formulation of [74] with a relation between electron density, electron temperature, line fluxes relative to the H$\beta$ line, and oxygen abundance, with results of $12 + \log(O/H) = 7.48$ and 7.65 for LRD J1025+1402 and COS-2987 respectively, as highlighted by the arrows in Figure 14b with other galaxies’ oxygen abundances from [50] also determined by the formulation of [74]. The generic relationship between oxygen abundance O/H and $T_e$ for H II regions is generally adopted independent of redshift $z$, as well as in the regression analysis presented in the next subsection.

The star-forming galaxy COS-2987 has a relatively low oxygen abundance, which generally follows the general downward trend in oxygen abundance in the early universe as seen in [50]. However, the LRD J1025+1402, even in a relatively local universe, has a low oxygen abundance profile.

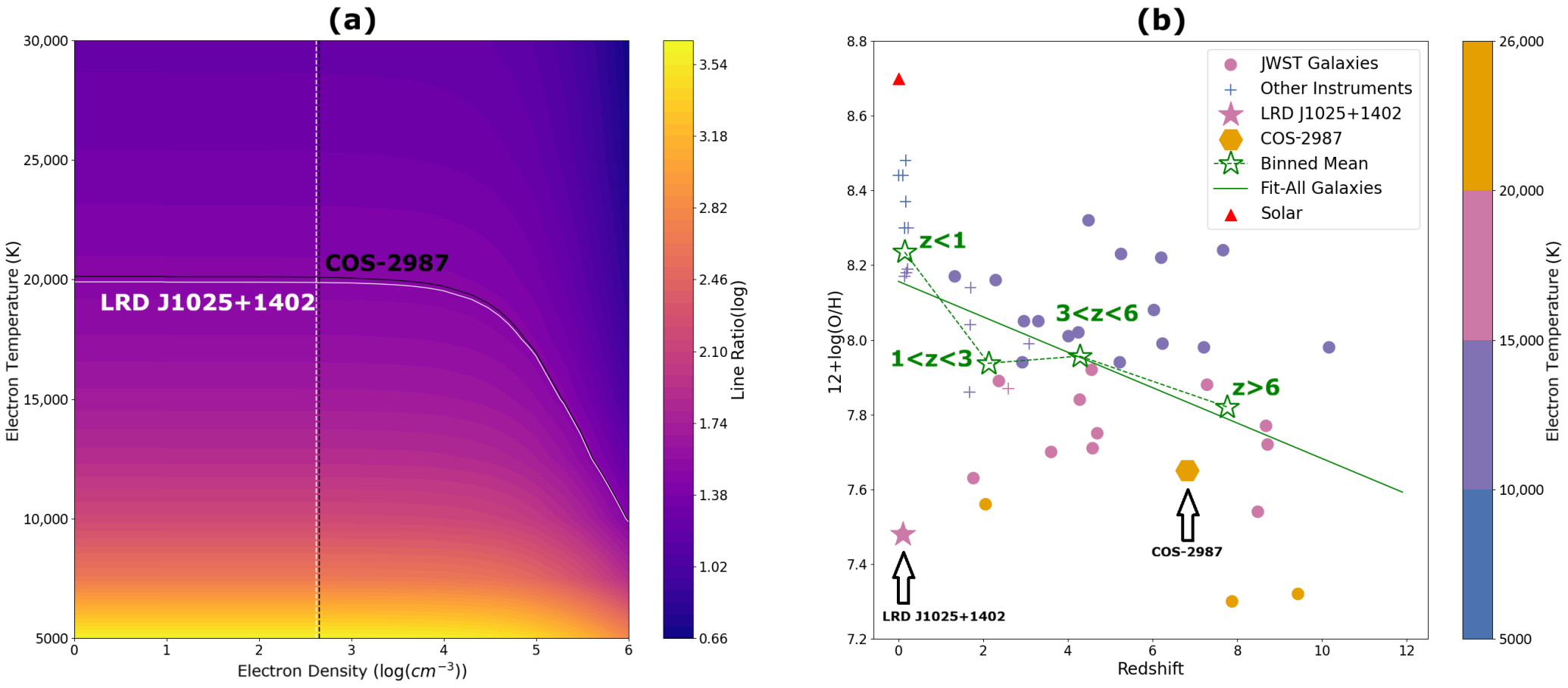

**Figure 14.** (**a**) The electron temperature diagnostics of LRD J1025+1402 (white lines) and COS-2987 (black lines). Vertical lines represent the electron density diagnostics from [SII] $\lambda$ 6718/ $\lambda$ 6732 (LRD J1025+1402) and [OII] $\lambda$ 3729/ $\lambda$ 3726 (COS-2987). Two contours represent the [OIII] $\lambda$ 5007/ $\lambda$ 4363 line ratio. Their intersection locates the electron temperatures of 19900K and 20100K for LRD J1025+1402 and COS-2987, respectively. (**b**) Oxygen abundance evolution with redshift of 44 galaxies observed by JWST and other instruments. Galaxies’ oxygen abundance data, represented by 44 circles and plus signs, come from [50]. In addition, two other objects, LRD J1025+1402 and COS-2987, are highlighted with arrows.

### 7.5.3. Machine Learning Analysis of Observational Spectra Using R-Matrix Atomic Data

The rapidly emerging field of AI makes it virtually imperative to incorporate its powerful mechanisms in nearly all scientific applications. That is especially the case in the analysis of massive datasets and projections based thereupon in predicting new phenomena that would otherwise be difficult or require too much effort and time. While it is not yet possible to automate complex scientific calculations per se, such as using the R-matrix codes, it is worthwhile to implement algorithms that can process their large-scale data for novel applications. We present an exemplar pertaining to the analysis of spectral observations of H II regions of high-$z$ galaxies reported in previous sections. While we computed line emissivity ratios of several ions for an extensive analysis of space-based JWST and ground-based VLT and Keck observations [50], this also provided an opportunity to further extend it using a machine learning algorithm developed specifically for this purpose. The entire sequence relating this to fundamental atomic physics R-matrix calculations then entails: collision strengths — Maxwellian-averaged rate coefficients — level populations and line emissivities — comparison with observed line ratios — determination of astrophysical parameters — temperature, density and abundances in individual galaxies as a function of redshift and corresponding age of the Universe. The result was to further strengthen the main conclusion of the project, that the chemical evolution of elements other than primordial H and He, and formation of fully formed galaxies themselves, occurred within a few hundred million years of the origin of the Universe, much earlier than 2–3 billion years after the Big Bang as heretofore believed, with relatively slow evolution of elemental abundances thereafter compared to the present epoch at $z = 0$, as seen in Figure 14b. The technical steps and correlations of the datasets are as follows.

Extending previous work [50], we re-examine the machine learning analysis reported there. The companion analysis of 44 JWST/VLT/Keck galaxies [50] trained regression models on redshift $z$ and $R$-matrix-derived electron temperature $T_e$([O III]) to predict 12+log(O/H), reporting a single-split test $R^2 = 0.832$ (Ridge) alongside a 5-fold cross-validated $R^2$ of only $0.34 \pm 0.86$—a substantial, unexplained gap between the two.

We revisit this using the same $(z, T_e)$ feature set on the 44-galaxy sample with complete density measurements, under a controlled 5-fold CV protocol (shuffled folds, standardized features). This recovers $R^2 = 0.90 \pm 0.03$ for Ridge (comparable for Random Forest and Gradient Boosting; Figure 15b), far more stable than previously reported. Constructing folds without shuffling—i.e., against the table's near-redshift ordering—degrades stability to $R^2 = 0.85 \pm 0.11$, indicating that fold construction relative to the data's redshift ordering is a likely contributor to the earlier instability, rather than the underlying $z$-$T_e$-O/H relation itself being unreliable.

We further test whether electron density $N_e$—derived from the same R-matrix collisional-excitation framework as $T_e$, via the [O II]/[S II] doublet ratios—adds predictive information. Adding $\log N_e$ as a third feature does not improve any of the three algorithms (Figure 15a: Ridge $0.90 \rightarrow 0.89$, Random Forest $0.89 \rightarrow 0.87$, Gradient Boosting $0.89 \rightarrow 0.86$), consistent with $N_e$ tracing H II region compactness and ionization structure rather than gas-phase abundance directly. Together, these results show that the $(z, T_e)$-O/H relation is a practical machine-learning target once properly cross-validated, with further gains more likely to come from additional temperature- or ionization-sensitive diagnostics than from density alone.

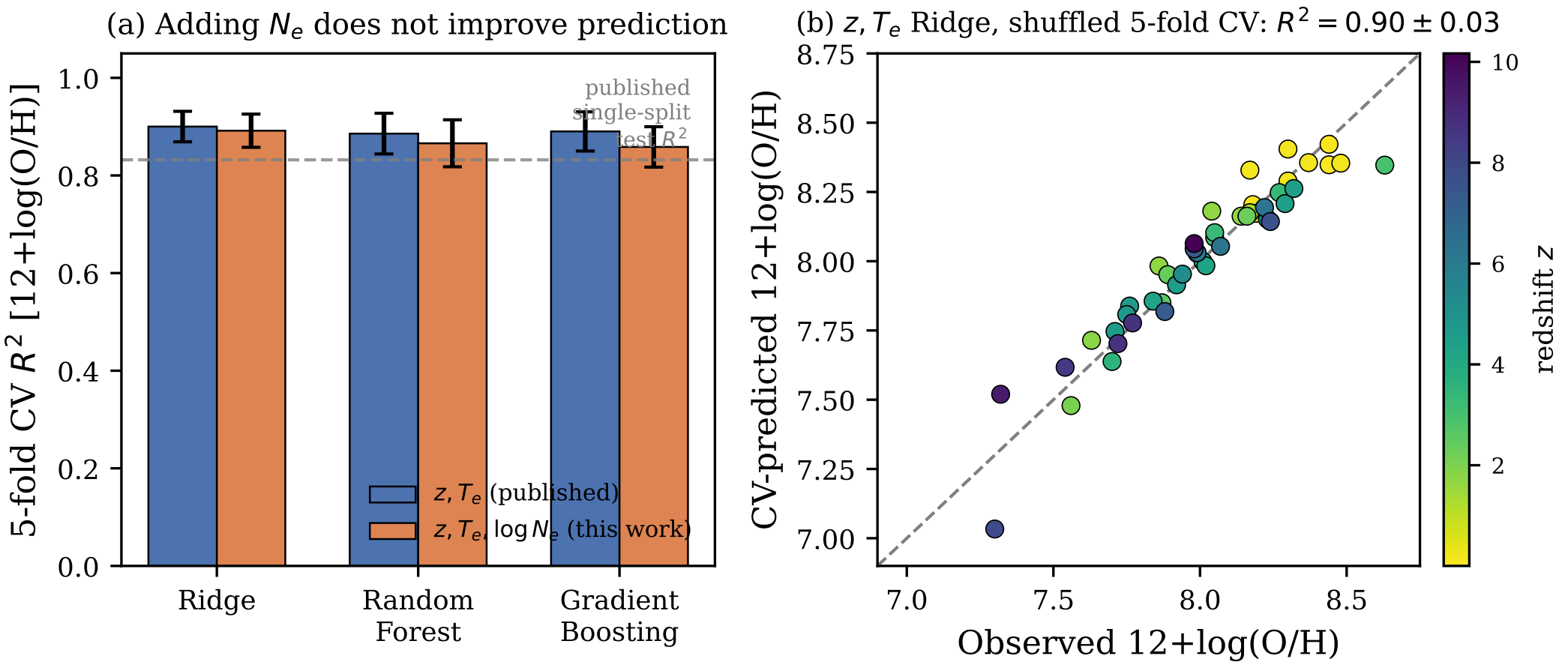

**Figure 15.** (**a**) Five-fold cross-validated $R^2$ for 12+log(O/H) using the published $(z, T_e)$ feature set versus the $(z, T_e, \log N_e)$ extension, for the same three algorithms as in [50]. (**b**) Predicted vs. observed abundance for the $(z, T_e)$ Ridge model under shuffled 5-fold CV ($R^2 = 0.90 \pm 0.03$), colored by redshift; dashed line is 1:1.

## 8. Conclusions

The current status and future plans for the utilization of the powerful and versatile R-matrix method in the close-coupling approximation are presented for laboratory and astrophysical applications. Relativistic effects are considered in BPRM calculations in intermediate coupling, or in DARC calculations in jj-coupling. A comparison is made with DW and RDW calculations without channel coupling and simpler approximations than BPRM. A sample of ongoing and heretofore unpublished material from new calculations, or extensions of published works, is given to illustrate the scope and extent of R-matrix work. Owing to the complexity of R-matrix calculations, particularly for large-scale projects as in the past, comparison with other methods should be useful in ascertaining differences in the accuracy of results for specific applications. Particular emphasis is placed on low-energy cross-sections where resonance structures may dominate due to strong coupling, especially in weak forbidden transitions where the BPRM method is most suitable. One particular extension of R-matrix results is the treatment of the dominant plasma broadening mechanisms on autoionizing resonances, with the important consequence that atomic cross-sections are rendered as three-dimensional functions of energy–temperature–density, and their effects are most directly manifest in high-energy-density plasma sources such as stellar interiors and inertial confinement fusion devices.

**Author Contributions:** A.K.P. edited and organized the material in the article. All co-authors contributed equally in separate subsections of Section 7, which present new calculations or extensions of published work in each subsection. All authors have read and agreed to the published version of the manuscript.

**Funding:** AKP and SNN acknowledge partial support for their work from the U.S. National Science Foundation grant AST-2407470. R.N. is grateful for the support of this research by the Department of Science and Technology (DST), New Delhi, through grant No. DST/WISE-PDF/PM-44/2024. NK sincerely thanks the Department of Science and Technology (DST), New Delhi, India, for providing him with a Senior Research Fellowship (SRF) under award number IF210224. AKSJ is also thankful to the Anusandhan National Research Foundation (ANRF), DST, India, for providing financial support under the project number CRG/2022/008061.

**Data Availability Statement:** The R-matrix data being computed will be made available from future publications. The data computed by the OSU group will be accessible via the online database Norad [51].

**Conflicts of Interest:** The authors declare no conflicts of interest.

## References

1. Lane, A.M.; Thomas, R.G. R-Matrix Theory of Nuclear Reactions. *Rev. Mod. Phys.* **1958**, *30*, 257–353. https://doi.org/10.1103/RevModPhys.30.257.
2. Burke, P.G. *R-Matrix Theory of Atomic Collisions*; Springer: Cham, Switzerland, 2011.
3. Seaton, M.J. Atomic data for opacity calculations: I. General description. *J. Phys. B At. Mol. Opt. Phys.* **1987**, *20*, 6363. https://doi.org/10.1088/0022-3700/20/23/026.
4. Berrington, K.A.; Burke, P.G.; Butler, K.; Seaton, M.J.; Storey, P.J.; Taylor, K.T.; Yan, Y. Atomic data for opacity calculations: II. Computational methods. *J. Phys. B At. Mol. Opt. Phys.* **1987**, *20*, 6379.
5. Pradhan, A.K.; Nahar, S.N. *Atomic Astrophysics and Spectroscopy*; Cambridge University Press: New York, NY, USA, 2011.
6. Hummer, D.G.; Berrington, K.A.; Eissner, W.; Pradhan, A.K.; Saraph, H.E.; Tully, J.A. Atomic data from the IRON Project. I. Goals and methods. *Astron. Astrophys.* **1993**, *279*, 298.
7. Berrington, K.A.; Eissner, W.; Norrington, P.H. RMATRX1: Belfast atomic R-matrix code. *Comput. Phys. Commun.* **1995**, *92*, 290–420.
8. Pradhan, A.K.; Nahar, S.N.; Eissner, W. R-matrix calculations for opacities: I. Methodology and computations. *J. Phys. B At. Mol. Opt. Phys.* **2024**, *57*, 125001. https://doi.org/10.1088/1361-6455/ad421c.

9. Nahar, S.N.; Zhao, L.; Eissner, W.; Pradhan, A.K. R-matrix calculations for opacities: II. Photoionization and oscillator strengths of iron ions Fe XVII, Fe XVIII and Fe XIX. *J. Phys. B At. Mol. Opt. Phys.* **2024**, *57*, 125002. https://doi.org/10.1088/1361-6455/ad4241.
10. Pradhan, A.K. R-matrix calculations for opacities: III. Plasma broadening of autoionizing resonances. *J. Phys. B At. Mol. Opt. Phys.* **2024**, *57*, 125003. https://doi.org/10.1088/1361-6455/ad421d.
11. Zhao, L.; Nahar, S.N.; Pradhan, A.K. R-matrix calculations for opacities: IV. Convergence, completeness, and comparison of relativistic R-matrix and distorted wave calculations for Fe XVII and Fe XVIII. *J. Phys. B At. Mol. Opt. Phys.* **2024**, *57*, 125004. https://doi.org/10.1088/1361-6455/ad45f6.
12. Chari, D.; Nahar, S.N.; Pradhan, A.K. R-matrix calculations for opacities: V. Temperature-density dependence of photoabsorption cross sections and opacity spectra of oxygen ions O VI and O VII. *J. Phys. B At. Mol. Opt. Phys.* **2026**. https://doi.org/10.1088/1361-6455/ae8c98.
13. Pradhan, A.K.; Nahar, S.N. The Opacity Project: R-Matrix Calculations for Opacities of High-Energy-Density Astrophysical and Laboratory Plasmas. *Atoms* **2025**, *13*, 85.
14. Singh, A.K.; Dawra, D.; Dimri, M.; Jha, A.K.S.; Sharma, R.; Mohan, M. Relativistic photoionization cross section calculations and resonance parameters for Mg-like Se XXIII. *Radiat. Phys. Chem.* **2020**, *168*, 108447. https://doi.org/10.1016/j.radphyschem.2019.108447.
15. Dawra, D.; Dimri, M.; Singh, A.K.; Jha, A.K.S.; Pandey, R.K.; Mohan, M. Theoretical calculations of the photoionization cross sections for the ground and lowest two excited states of Ni XVIII ion. *Eur. Phys. J. D* **2022**, *76*, 59. https://doi.org/10.1140/epjd/s10053-022-00362-1.
16. Verma, N.; Jha, A.K.S.; Dawra, D.; Dimri, M.; Mohan, M. Photoionization of Na-like Si IV using R-matrix method. *Eur. Phys. J. D* **2023**, *77*, 134. https://doi.org/10.1140/epjd/s10053-023-00716-3.
17. Singh, A.K.; Dawra, D.; Dimri, M.; Jha, A.K.S.; Mohan, M. Relativistic R-matrix calculations of photoionization cross sections of Cu XVIII. *Eur. Phys. J. D* **2019**, *73*, 85. https://doi.org/10.1140/epjd/e2019-90464-x.
18. Mohan, M.; Le Dourneuf, M.; Hibbert, A.; Burke, P.G. Photoionization of Al IV (neon-type) from its ground 2s2 2p6 1Se and excited 2s2 2p5 3p 3Po, 1Po, 3Se states using the R-matrix method. *Pramana* **1999**, *53*, 733–741. https://doi.org/10.1007/s12043-999-0108-6.
19. Mohan, M.; Sharma, R.; Prasad, V.; Le Dourneuf, M. Photoionization of ground and excited states of neon-like K X. *Phys. Scr.* **1997**, *56*, 275–278. https://doi.org/10.1088/0031-8949/56/3/008.
20. Ramsbottom, C.; Ballance, C.; McCann, M. R-matrix atomic data for application in astrophysics and fusion. *Eur. Phys. J. D* **2023**, *77*, 71.
21. Nahar, S.N.; Pradhan, A.K. K-alpha resonance fluorescence in Al, Ti, Cu and potential applications for X-ray sources. *J. Quant. Spectrosc. Radiat. Transf.* **2015**, *155*, 32–48. https://doi.org/10.1016/j.jqsrt.2014.10.015.
22. Lim, S.N.; Pradhan, A.K.; Barth, R.F.; Nahar, S.N.; Nakkula, R.J.; Yang, W.; Palmer, A.M.; Turro, C.; Weldon, M.; Bell, E.H.; et al. Tumoricidal activity of low-energy 160-KV versus 6-MV X-rays against platinum-sensitized F98 glioma cells. *J. Radiat. Res.* **2015**, *56*, 77–89.
23. Pradhan, A.K.; Nahar, S.N.; Montenegro, M.; Yu, Y.; Zhang, H.L.; Sur, C.; Mrozik, M.; Pitzer, R.M. Resonant X-ray Enhancement of the Auger Effect in High-Z Atoms, Molecules, and Nanoparticles: Potential Biomedical Applications. *J. Phys. Chem. A* **2009**, *113*, 12356–12363. PMID: 19888772. https://doi.org/10.1021/jp904977z.
24. Montenegro, M.; Nahar, S.N.; Pradhan, A.K.; Huang, K.; Yu, Y. Monte Carlo Simulations and Atomic Calculations for Auger Processes in Biomedical Nanotheranostics. *J. Phys. Chem. A* **2009**, *113*, 12364–12369. https://doi.org/10.1021/jp905323y. PMID: 19711928.
25. Westphal, M.S.; Lim, S.N.; Nahar, S.N.; Chowdhury, E.; Pradhan, A.K. Broadband, monochromatic and quasi-monochromatic x-ray propagation in multi-Z media for imaging and diagnostics. *Phys. Med. Biol.* **2017**, *62*, 6361. https://doi.org/10.1088/1361-6560/aa7cd6.
26. Zatsarinny, O. BSR: B-spline atomic R-matrix codes. *Comput. Phys. Commun.* **2006**, *174*, 273–356.
27. Wang, Y.; Zatsarinny, O.; Bartschat, K. *B*-spline *R*-matrix-with-pseudostates calculations for electron-impact excitation and ionization of nitrogen. *Phys. Rev. A* **2014**, *89*, 062714. https://doi.org/10.1103/PhysRevA.89.062714.
28. Tennyson, J. Electron–molecule collision calculations using the R-matrix method. *Phys. Rep.* **2010**, *491*, 29–76.
29. Madden, D.; Tennyson, J.; Zhang, R. R-matrix with Pseudo-States (RMPS) method: Application to CH+ resonances curves. *J. Physics Conf. Ser.* **2011**, *300*, 012017.
30. Burke, P.G.; Robb, W.D. The R-matrix theory of atomic processes. *Adv. At. Mol. Phys.* **1975**, *11*, 143.
31. Norrington, P. *DARC Manual*; Queen's University Belfast: Belfast, UK, 2009.
32. Eissner, W.; Jones, M.; Nussbaumer, H. Techniques for the calculation of atomic structures and radiative data including relativistic corrections. *Comput. Phys. Commun.* **1974**, *8*, 270.
33. Grant, I.; Quiney, H. GRASP: The Future? *Atoms* **2022**, *10*, 108.

34. Pradhan, A.K.; Norcross, D.W.; Hummer, D.G. Cross sections and excitation rates for electron collisions with heliumlike ions. *Phys. Rev. A* **1981**, *23*, 619–631. https://doi.org/10.1103/PhysRevA.23.619.
35. Gu, M.F. The flexible atomic code. *Can. J. Phys.* **2008**, *86*, 675.
36. Griffin, D.C.; Badnell, N.R.; Pindzola, M.S. R-matrix electron-impact excitation cross sections in intermediate coupling: An MQDT transformation approach. *J. Phys. B At. Mol. Opt. Phys.* **1998**, *31*, 3713.
37. Del Zanna, G.; Liang, G.; Mao, J.; Badnell, N.R. UK APAP R-Matrix Electron-Impact Excitation Cross-Sections for Modelling Laboratory and Astrophysical Plasma. *Atoms* **2025**, *13*, 44. https://doi.org/10.3390/atoms13050044.
38. The Opacity Project Team. *The Opacity Project*; Institute of Physics Publishing: Bristol, UK, 1995–1996; Volume 1–2.
39. Seaton, M.J.; Yan, Y.; Mihalas, D.; Pradhan, A.K. Opacities for stellar envelopes. *Mon. Not. R. Astron. Soc.* **1994**, *266*, 805.
40. Mendoza, C.; Seaton, M.J.; Buerger, P.; Bellorín, A.; Meléndez, M.; González, J.; Rodríguez, L.S.; Palacios, E.; Pradhan, A.K.; Zeippen, C.J. OPserver: Interactive online computations of opacities and radiative accelerations. *Mon. Not. R. Astron. Soc.* **2007**, *378*, 1031.
41. Bailey, J.E.; Nagayama, T.; Loisel, G.P.; Rochau, G.A.; Blancard, C.; Colgan, J.; Cosse, P.; Faussurier, G.; Fontes, C.J.; Gilleron, F.; et al. A higher-than-predicted measurement of iron opacity at solar interior temperatures. *Nature* **2015**, *517*, 56–59.
42. Nahar, S.N.; Pradhan, A.K. Large enhancement in high-energy photoionization of Fe XVII and missing continuum plasma opacity. *Phys. Rev. Lett.* **2016**, *116*, 235003.
43. Blancard, C.; Colgan, J.; Cossé, P.; Faussurier, G.; Fontes, C.J.; Gilleron, F.; Golovkin, I.; Hansen, S.B.; Iglesias, C.A.; Kilcrease, D.P.; et al. Comment on Large Enhancement in High-Energy Photoionization of Fe XVII and Missing Continuum Plasma Opacity. *Phys. Rev. Lett.* **2016**, *117*, 249501.
44. Delahaye, F.; Ballance, C.P.; Smyth, R.T.; Badnell, N.R. Quantitative comparison of opacities calculated using the R-matrix and distorted-wave methods: Fe XVII. *Mon. Not. R. Astron. Soc.* **2021**, *508*, 421–432.
45. Mayes, D.; Hobbs, B.; Heeter, R.; Perry, T.; Johns, H.; Opachich, Y.; Hohenberger, M.; Bradley, P.; Dutra, E.; Fontes, C.; et al. Overview of oxygen opacity experiments at the National Ignition Facility and investigation of potential systematic errors. *High Energy Density Phys.* **2025**, *55*, 101177. https://doi.org/10.1016/j.hedp.2025.101177.
46. Hoy, K.; Nahar, S.N.; Pradhan, A.K. Biosignature line ratios of [P III] in exoplanetary and nebular environments. *Mon. Not. R. Astron. Soc. Lett.* **2023**, *521*, L48–L52. https://doi.org/10.1093/mnrasl/slad024.
47. Samak, Z.; Nahar, S.N.; Pradhan, A.K. Emissivity line ratios for [Mn III] and spectral diagnostics of HII regions. *Mon. Not. R. Astron. Soc.* **2026**, *550*, stag1304.
48. Osterbrock, D.E.; Ferland, G.J. *Astrophysics of Gaseous Nebulae and Active Galactic Nuclei*, 2nd ed.; University Science Books: Sausalito, CA, USA, 2006.
49. Dopita, M.A.; Sutherland, R.S. *Astrophysics of the Diffuse Universe*; Springer Science & Business Media: Berlin/Heidelberg, Germany, 2013.
50. Bhandari, V.; Xu, M.; Nahar, S.N.; Pradhan, A.K. [O iii] line ratios and evolution of oxygen abundance with redshift using JWST–VLT–Keck observations. *Mon. Not. R. Astron. Soc.* **2026**, *549*, stag955.
51. Nahar, S.N. Database NORAD-Atomic-Data for Atomic Processes in Plasma. *Atoms* **2020**, *8*, 68. https://norad.astronomy.osu.edu/.
52. Nahar, S.N.; Hinojosa, G. (Eds.). *Photoionization of Atoms*; MDPI: Basel, Switzerland, 2024. https://doi.org/10.3390/books978-3-7258-2672-8.
53. Pradhan, A.K.; Zhang, H.L. Electron collisions with atomic ions. In *Photon and Electron Interactions with Atoms, Molecules and Ions*; Itikawa, Y., Ed.; Springer: Berlin/Heidelberg, Germany, 2001; Volume 17B, *Landolt-Börnstein, Group I: Elementary Particles, Nuclei and Atoms*.
54. Nahar, S.N.; Pradhan, A.K. Electron-ion recombination in the close-coupling approximation. *Phys. Rev. Lett.* **1992**, *68*, 1488–1491. https://doi.org/10.1103/PhysRevLett.68.1488.
55. Nahar, S.N.; Pradhan, A.K. Unified treatment of electron-ion recombination in the close-coupling approximation. *Phys. Rev. A* **1994**, *49*, 1816–1835. https://doi.org/10.1103/PhysRevA.49.1816.
56. Nahar, S.N.; Pradhan, A.K. Self-consistent R-matrix approach to photoionization and unified electron–ion recombination. *Radiat. Phys. Chem.* **2004**, *70*, 323–344. https://doi.org/10.1016/j.radphyschem.2003.12.019.
57. Bautista, M.A.; Badnell, N.R. Dielectronic recombination data for dynamic finite-density plasmas. XII. The helium isoelectronic sequence. *Astron. Astrophys.* **2007**, *466*, 755–762.
58. Verner, D.A.; Ferland, G.J. Atomic data for astrophysics. I. Radiative recombination rates for H-like, He-like, Li-like, and Na-like ions over a broad range of temperature. *Astrophys. J. Suppl. Ser.* **1996**, *103*, 467.
59. Romanik, C.J. The dielectronic recombination rate coefficients for ions in the He, Li, Be, and Ne isoelectronic sequences. *Astrophys. J.* **1988**, *330*, 1022.
60. Maciá, E. The role of phosphorus in chemical evolution. *Chem. Soc. Rev.* **2005**, *34*, 691–701.

61. Koo, B.C.; Lee, Y.H.; Moon, D.S.; Yoon, S.C.; Raymond, J.C. Phosphorus in the young supernova remnant Cassiopeia A. *Science* **2013**, *342*, 1346–1348.
62. Naghma, R.; Nahar, S.N.; Pradhan, A.K. Collision strengths for FIR and UV transitions in P III and the phosphorus abundance. *Mon. Not. R. Astron. Soc. Lett.* **2018**, *479*, L60–L64. https://doi.org/10.1093/mnrasl/sly095.
63. Li, X.; Rosmej, F.B.; Lisitsa, V.S.; Astapenko, V.A. An analytical plasma screening potential based on the self-consistent-field ion-sphere model. *Phys. Plasmas* **2019**, *26*, 033301. https://doi.org/10.1063/1.5055689.
64. Bailey, J.E.; Mayes, D.C.; Loisel, G.P.; Nagayama, T.; Aberg, D.; Blancard, C.; Colgan, J.; Cossé, P.; Dunham, G.S.; Faussurier, G.; et al. Oxygen Opacity Measurements at High-Energy-Density Conditions. *Phys. Rev. Lett.* **2025**, *135*, 205101. https://doi.org/10.1103/n2k6-358d.
65. Yang, Y.; Dipti.; Foster, A.R.; Gall, A.C.; Brickhouse, N.; Szypryt, P.; O’Neil, G.C.; Hosier, A.T.; Naing, A.S.; Tan, J.N.; et al. Experimental electron impact ionization cross sections of Fe XXV and Maxwellian-averaged rate coefficients. *Astron. Astrophys.* **2025**, *700*, A263. https://doi.org/10.1051/0004-6361/202554332.
66. Matthee, J.; Naidu, R.P.; Brammer, G.; Chisholm, J.; Eilers, An.; Goulding, A.; Greene, J.; Kashino, D.; Labbe, I.; Lilly, S.J.; et al. Little Red Dots: An abundant population of faint active galactic nuclei at z $\sim$ 5 revealed by the EIGER and FRESCO JWST surveys. *Astrophys. J.* **2024**, *963*, 129.
67. Greene, J.E.; Labbe, I.; Goulding, A.D.; Furtak, L.J.; Chemerynska, I.; Kokorev, V.; Dayal, P.; Volonteri, M.; Williams, C.C.; Wang, B.; et al. UNCOVER spectroscopy confirms a surprising ubiquity of active galactic nuclei in red galaxies at z $>$ 5. *Astrophys. J.* **2024**, *964*, 39.
68. Inayoshi, K.; Maiolino, R. Extremely dense gas around little red dots and high-redshift active galactic nuclei: A nonstellar origin of the Balmer break and absorption features. *Astrophys. J. Lett.* **2025**, *980*, L27.
69. Naidu, R.P.; Matthee, J.; Katz, H.; de Graaff, A.; Oesch, P.; Smith, A.; Greene, J.E.; Brammer, G.; Weibel, A.; Hviding, R.; et al. A “Black Hole Star” reveals the remarkable gas-enshrouded hearts of the Little Red Dots. *arXiv* **2025**, arXiv:2503.16596.
70. D’Eugenio, F.; Nelson, E.; Ji, X.; Baggen, J.; Greene, J.; Labbé, I.; Pezzulli, G.; Brown, V.; Maiolino, R.; Matthee, J.; et al. Irony at z=6.68: A bright AGN with forbidden Fe emission and multi-component Balmer absorption. *arXiv* **2025**. https://doi.org/10.48550/arXiv.2510.00101.
71. Korber, D.; Marques-Chaves, R.; Schaerer, D.; Brammer, G.; Aravindan, A.; Basu, A.; Fei, Q.; Giovinazzo, E.; Kokorev, V.; Saldana-Lopez, A.; et al. GLIMPSED: Direct evidence for a fast AGN-driven outflow from a z=6.64 Little Red Dot host galaxy. *arXiv* **2026**. https://doi.org/10.48550/arXiv.2604.08687.
72. Ji, X.; D’Eugenio, F.; Juodžbalis, I.; Walton, D.J.; Fabian, A.C.; Maiolino, R.; Ramos Almeida, C.; Acosta Pulido, J.A.; Belokurov, V.A.; Isobe, Y.; et al. Lord of LRDs: Insights into a “Little Red Dot” with a Low-ionization Spectrum at $z = 0.1$. *Mon. Not. R. Astron. Soc.* **2026**, *545*, staf2235. https://doi.org/10.1093/mnras/staf2235.
73. Usui, M.; Mawatari, K.; Álvarez-Márquez, J.; Hashimoto, T.; Sugahara, Y.; Marques-Chaves, R.; Inoue, A.K.; Colina, L.; Arribas, S.; Blanco-Prieto, C.; et al. RIOJA. JWST and ALMA Unveil the Inhomogeneous and Complex Interstellar Medium Structure in a Star-forming Galaxy at z = 6.81. *Astrophys. J. Lett.* **2025**, *991*, L38. https://doi.org/10.3847/2041-8213/ae0574.
74. Izotov, Y.I.; Stasińska, G.; Meynet, G.; Guseva, N.G.; Thuan, T.X. The chemical composition of metal-poor emission-line galaxies in the Data Release 3 of the Sloan Digital Sky Survey. *Astron. Astrophys.* **2006**, *448*, 955–970. https://doi.org/10.1051/0004-6361:20053763.